\PassOptionsToPackage{table}{xcolor}
\documentclass[compsoc,conference,a4paper,10pt,times]{IEEEtran}
\IEEEoverridecommandlockouts
\usepackage{cite}
\usepackage{hyperref}
\usepackage{cleveref}

\usepackage{booktabs}
\usepackage{algorithm}
\usepackage{algorithmicx}
\usepackage{algpseudocode}

\algrenewcommand{\algorithmiccomment}[1]{\hfill\textcolor{gray}{\textit{// #1}}}

\usepackage{url}

\usepackage[table]{xcolor}

\def\paperisdone{1}
\ifx\paperisdone\undefined

\newcommand{\authnote}[2]{[\textcolor{red}{#1: }\textcolor{blue}{#2}]}
\newcommand{\GP}[1]{\authnote{GP}{#1}}
\newcommand{\alex}[1]{\authnote{Alex}{#1}}
\newcommand{\tim}[1]{\authnote{Tim}{#1}}
\newcommand{\prerak}[1]{\authnote{Prerak}{#1}}
\newcommand{\gianluca}[1]{\authnote{Gianluca}{#1}}

\newcommand{\empirical}[1]{\setlength{\fboxsep}{1pt}\fbox{#1}}

\else
\newcommand{\authnote}[2]{}
\newcommand{\GP}[1]{}
\newcommand{\alex}[1]{}
\newcommand{\tim}[1]{}
\newcommand{\prerak}[1]{}
\newcommand{\gianluca}[1]{}
\newcommand{\empirical}[1]{#1}

\fi

\newcommand{\toolname}{\textsc{Scannolo}}
\newcommand{\oldtoolname}{\yurascanner}
\newcommand{\yurascanner}{\textsc{Yura}}
\newcommand{\longyurascanner}{\textsc{YuraScanner}}

\newcommand{\blackwidow}{\textsc{BW}}
\newcommand{\blackostrich}{\textsc{BO}}
\newcommand{\zap}{\textsc{ZAP}}
\newcommand{\arachni}{\textsc{Arach}}
\newcommand{\wapiti}{\textsc{Wap}}

\newcommand{\jaek}{\textsc{j\"{A}k}}

\newcommand{\longblackwidow}{{BlackWidow}}
\newcommand{\longblackostrich}{{BlackOstrich}}
\newcommand{\longzap}{{Zed Attack Proxy}}
\newcommand{\longarachni}{{Arachni}}
\newcommand{\longwapiti}{{Wapiti}}

\newcommand{\shortpentestgpt}{{PGPT}}
\newcommand{\shortpentagi}{{PAGI}}
\newcommand{\pentestgpt}{{PentestGPT}}
\newcommand{\pentagi}{{PentAGI}}

\newcommand{\comscannerone}{{Com.\#1}} %
\newcommand{\comscannertwo}{{Com.\#2}} %
\newcommand{\comscannerthree}{{Com.\#3}} %
\newcommand{\comscannerfour}{{Com.\#4}} %

\newcommand{\longcomscannerone}{{Commercial Scanner \#1}}
\newcommand{\longcomscannertwo}{{Commercial Scanner \#2}}
\newcommand{\longcomscannerthree}{{Commercial Scanner \#3}}
\newcommand{\longcomscannerfour}{{Commercial Scanner \#4}}

\newcommand{\sqlmap}{\textit{sqlmap}}
\newcommand{\evocrawl}{\textit{EvoCrawl}}
\newcommand{\spiderscents}{\textit{Spider-Scents}}

\newcommand{\dolibarrname}{\textit{Dolibarr}}

\newcommand{\forkcmsname}{\textit{ForkCMS}}
\newcommand{\limesurveyname}{\textit{LimeSurvey}}
\newcommand{\microwebername}{\textit{Microweber}}

\newcommand{\prestashopname}{\textit{PrestaShop}}
\newcommand{\rosariosisname}{\textit{RosarioSIS}}
\newcommand{\showdocname}{\textit{ShowDoc}}
\newcommand{\wordpressname}{\textit{WordPress}}

\newcommand{\dolibarr}{\dolibarrname{} 16.0.1}
\newcommand{\dolibarrlatest}{\dolibarrname{} 21.0.0}
\newcommand{\forkcms}{\forkcmsname{} 5.10.0}
\newcommand{\forkcmslatest}{\forkcmsname{} 5.12.0}
\newcommand{\limesurveylatest}{\limesurveyname{} 6.12.2}
\newcommand{\limesurveyvtwo}{\limesurveyname{} 2.72.3}
\newcommand{\limesurveyvthreea}{\limesurveyname{} 3.17.13}
\newcommand{\limesurveyvthreeb}{\limesurveyname{} 3.21.1}
\newcommand{\microweber}{\microwebername{} 1.3.0}
\newcommand{\microweberlatest}{\microwebername{} 2.0.19}

\newcommand{\prestashop}{\prestashopname{} 2.1.0}
\newcommand{\prestashoplatest}{\prestashopname{} 3.0.2}
\newcommand{\rosariosis}{\rosariosisname{} 8.9.4}
\newcommand{\rosariosislatest}{\rosariosisname{} 12.2.2}
\newcommand{\showdoc}{\showdocname{} 2.10.2}
\newcommand{\showdoclatest}{\showdocname{} 3.3.1}
\newcommand{\wordpress}{\wordpressname{} 6.7.2}

\usepackage{listings}
\usepackage[framemethod=tikz]{mdframed}

\usepackage{tabularx}

\definecolor{red}{RGB}{255, 0, 0}
\definecolor{orange}{RGB}{255, 165, 0}
\definecolor{green}{RGB}{0, 128, 0}
\definecolor{blue}{RGB}{0, 0, 255}
\definecolor{lightgray}{rgb}{0.95, 0.95, 0.95}
\definecolor{darkgray}{rgb}{0.4, 0.4, 0.4}
\definecolor{purple}{rgb}{0.65, 0.12, 0.82}
\definecolor{ocherCode}{RGB}{155, 0, 134} %
\definecolor{blueCode}{rgb}{0, 0, 0.93} %
\definecolor{greenCode}{rgb}{0, 0.6, 0} %

\newmdenv[
  linecolor=gray,
  linewidth=1pt,
  roundcorner=1pt,
  skipabove=2pt,
  skipbelow=2pt,
  backgroundcolor=gray!3,
  innerleftmargin=5pt,
  innerrightmargin=5pt,
  innertopmargin=5pt,
  innerbottommargin=0pt,
]{orangemdf}

\newmdenv[
  linecolor=green,
  linewidth=1pt,
  roundcorner=3pt,
  skipabove=2pt,
  skipbelow=2pt,
  backgroundcolor=green!3,
  innerleftmargin=5pt,
  innerrightmargin=5pt,
  innertopmargin=5pt,
  innerbottommargin=0pt,
]{greenmdf}

\newmdenv[
  linecolor=blue,
  linewidth=1pt,
  roundcorner=3pt,
  skipabove=2pt,
  skipbelow=2pt,
  backgroundcolor=blue!3,
  innerleftmargin=5pt,
  innerrightmargin=5pt,
  innertopmargin=5pt,
  innerbottommargin=0pt,
]{bluemdff}

\lstdefinelanguage{LLMPrompt}{
  morekeywords={\{example_current_state\}, \{example_task_descr\}, \{example_last_steps\}, \{example_next_command\}, \{current_state\}, \{task_descr\}, \{last_steps\}, \{next_command\}, \{example_form\}, \{example_commands\}, \{current_form\}, \{page\}},
  sensitive=false,
  keywordstyle=\color{red}\itshape\bfseries,
  comment=[l]{\#},
  morecomment=[s]{/*}{*/},
  commentstyle=\color{gray}\itshape,
  alsoletter={\{,\}},
}

\lstdefinelanguage{HTML}{
    sensitive=true,
    keywords={%
    typeof, new, true, false, catch, function, return, null, catch, switch, var, if, in, while, do, else, case, break,
    html, title, meta, style, head, body, script, canvas,
    border:, transform:, -moz-transform:, transition-duration:, transition-property:,
    transition-timing-function:
    },
    otherkeywords={<, >, \/},
    ndkeywords={class, export, boolean, throw, implements, import, this},
    comment=[l]{//},
    morecomment=[s]{/*}{*/},
    morecomment=[s]{<!}{>},
    morestring=[b]',
    morestring=[b]",
    alsoletter={-},
    alsodigit={:}
}
\lstdefinelanguage{JSON}{
    basicstyle={\footnotesize\ttfamily},
    showstringspaces=false,
    breaklines=true,
    frame=lines,
    literate=
     *{0}{{{\color{blue}0}}}{1}
      {1}{{{\color{blue}1}}}{1}
      {2}{{{\color{blue}2}}}{1}
      {3}{{{\color{blue}3}}}{1}
      {4}{{{\color{blue}4}}}{1}
      {5}{{{\color{blue}5}}}{1}
      {6}{{{\color{blue}6}}}{1}
      {7}{{{\color{blue}7}}}{1}
      {8}{{{\color{blue}8}}}{1}
      {9}{{{\color{blue}9}}}{1}
      {\{}{{{\color{green}{\{}}}}{1}
      {\}}{{{\color{green}{\}}}}}{1}
      {[}{{{\color{red}{[}}}}{1}
      {]}{{{\color{red}{]}}}}{1},
    morestring=[b]',
    morestring=[b]",
}

 \usepackage{float}

\crefname{lstlisting}{listing}{listings}
\Crefname{lstlisting}{Listing}{Listings}

\crefname{figure}{Figure}{Figures}
\Crefname{figure}{Figure}{Figures}

\makeatletter
\AtBeginDocument{%
  \@ifundefined{appendix}{}{%
    \let\oldappendix\appendix
    \renewcommand\appendix{%
      \oldappendix
      \crefalias{figure}{figure}%
      \crefalias{table}{table}%
    }%
  }%
}
\makeatother

\usepackage{makecell}
\usepackage{comment}

\usepackage{tikz}

\usepackage{tcolorbox}
\newtcolorbox{resultbox}{
  colback=gray!15,
  colframe=gray!40,
  boxrule=0.5pt,
  arc=1mm,
  left=0.5mm,
  right=0.5mm,
  top=0.5mm,
  bottom=0.5mm
}

\newlength{\authorcolwidth}
\newcommand{\authorname}[1]{\makebox[\authorcolwidth][c]{#1}}

\begin{document}

\title{Rethinking LLM-based Web Vulnerability Scanning with Bounded Agency}

\author{\IEEEauthorblockN{\authorname{Gianluca De Stefano\textsuperscript{*}}}
\IEEEauthorblockA{\textit{CISPA} \\
Saarbrücken, Germany \\
gianluca.de-stefano@cispa.de}
\and[]
\IEEEauthorblockN{\authorname{Aleksei Stafeev\textsuperscript{*}}}
\IEEEauthorblockA{\textit{CISPA} \\
Saarbrücken, Germany \\
aleksei.stafeev@cispa.de}
\and[]
\IEEEauthorblockN{\authorname{Prerak Mittal}}
\IEEEauthorblockA{\textit{CISPA} \\
Saarbrücken, Germany \\
prerak.mittal@cispa.de}
\and[]
\IEEEauthorblockN{\authorname{Tim Recktenwald}}
\IEEEauthorblockA{\textit{CISPA} \\
Saarbrücken, Germany \\
recktenwald\_tim@web.de}
\and[\hfill\mbox{}\break\mbox{}\hfill] %
\IEEEauthorblockN{\authorname{Davide Bombelli}}
\IEEEauthorblockA{\textit{CISPA} \\
Saarbrücken, Germany \\
davide.bombelli@cispa.de}
\and[]
\IEEEauthorblockN{\authorname{Andrea Lanzi}}
\IEEEauthorblockA{\textit{University of Milan} \\
Milan, Italy \\
andrea.lanzi@unimi.it}
\and[]
\IEEEauthorblockN{\authorname{Giancarlo Pellegrino}}
\IEEEauthorblockA{\textit{CISPA} \\
Saarbrücken, Germany \\
pellegrino@cispa.de}
}

\maketitle

{\renewcommand{\thefootnote}{*}\footnotetext{These authors contributed equally to this work.}}

\begin{abstract}
A web vulnerability scanner cannot find flaws in functionality it never visits. In today's web applications, much of the security-critical behavior sits behind multi-step, state-dependent interactions that automated tools still fail to navigate reliably, and traditional crawling strategies frequently break down on them. Large language models can reason about what a particular application does and how it is meant to be used, but turning that ability into a working scanner means tying such reasoning together across three tasks: finding workflows, recovering when their execution fails, and testing for vulnerabilities in a state-aware manner.

We introduce \toolname{}, an LLM-driven scanner built around application workflows. Its design deliberately limits the autonomy given to the model: LLM-based components are consulted only for judgments that depend on application semantics, whereas orchestration of the scan as a whole stays in explicit control logic. One component proposes workflows the application supports, a second chooses the browser actions needed to carry them out, and a third judges the outcome of each execution. A central scan loop combines their decisions and handles scheduling, state management, recovery, the recording of execution traces, and vulnerability testing.

Our evaluation compares \toolname{} with \empirical{10} leading ``classical'' scanners drawn from commercial, open-source, and academic sources, as well as \empirical{two} agentic penetration-testing tools, on \empirical{17} instances of \empirical{8} real-world web applications. \toolname{} explores more thoroughly than every competitor: it places first in both code and form coverage on \empirical{11} instances, reaches more known vulnerable endpoints than any other tool, and finds \empirical{24.62\%} more unique forms than the runner-up. Of the \empirical{73} confirmed true positives reported across all scanners, \toolname{} accounts for \empirical{49}; \empirical{13} of these are previously unknown vulnerabilities, and \empirical{34} were detected by no other tool.
\end{abstract}

\begin{IEEEkeywords}
Web Application Scanners, LLM, Crawling
\end{IEEEkeywords}

\section{Introduction}
Web application scanners automate vulnerability detection by exploring an application and testing the inputs they reach, making their effectiveness dependent on the quality of exploration. This is increasingly problematic for modern web applications, where security-relevant behavior often requires complex, stateful workflows involving authentication, object creation, and multi-step interactions. Despite recent ideas ranging from classical heuristics to learning-based and LLM-driven techniques, effective exploration for black-box web application scanning remains an open problem~\cite{stafeev2024sok,stafeev2024yurascanner}.

Prior work has explored a wide range of exploration strategies, including graph search, randomized exploration, model inference, reinforcement learning, and coverage-guided feedback~\cite{crawljax,jaek,procrawl,blackwidow,blackostrich,eots,jonker2020shepherd,liu2018reinforcement,feedex}, but these techniques still struggle to reliably expose deep, security-relevant application states~\cite{stafeev2024sok}.
More recently, LLM-based agents have emerged as a promising way to interact with web applications through human-like actions. However, general-purpose agentic browsing~\cite{BrowserUse} typically assumes that a visiting task is already specified; it can help perform that visit, but it does not solve the scanner's challenge of deciding which workflows should be attempted in the first place. \longyurascanner{}~\cite{stafeev2024yurascanner} addresses this gap by using an LLM to infer exploration tasks and execute them through browser actions. This enables it to reach deeper application states than traditional scanners, but its task generation remains largely tied to shallow, initially observed context, and the majority of generated tasks either do not correspond to real application functionality or fail during execution~\cite{stafeev2024yurascanner}. As a result, while proposed task-driven exploration improves reachability, it does not yet reliably translate into sustained attack-surface coverage.

Existing LLM-based security tools commonly use LLMs as high-level orchestration layers to sequence scanners, exploit modules, and other testing tools. This pattern appears across academic prototypes (e.g., PentestGPT~\cite{pentestgpt}, PentestAgent~\cite{pentestagent}), open-source frameworks (e.g., PentAGI~\cite{PentAGI}, hexstrike-ai~\cite{hexstrike-ai}), and commercial offerings (e.g., Aikido~\cite{aikido}). In these systems, web application exploration is commonly delegated to conventional crawlers or performed through actions selected from the currently visible page. These designs target broader pentesting workflows rather than maintaining a scan-wide exploration process that enumerates application functionality across states, tracks unexplored workflows, recovers from failed executions, and retains the context needed for subsequent vulnerability testing. Thus, how to combine semantic web interaction with systematic scan-wide exploration remains an open problem.

In this paper, we introduce \toolname{}, a workflow-aware web scanner that coordinates application-specific LLM decisions through explicit scan-wide control. We refer to this allocation of responsibilities as \emph{bounded LLM agency}: LLM-backed components make application-specific semantic decisions, while explicit control logic retains responsibility for scan-wide coordination. The generator proposes application workflows, the executor performs them through browser actions, and the evaluator assesses execution outcomes and diagnoses failures. The control loop manages task scheduling, scan state, retries, trace recording, and vulnerability testing.

The central exploration mechanism in \toolname{} is continuous task extraction within the scan's control loop. As new pages and application states are reached, the generator derives additional workflows instead of relying only on functionality visible at the beginning of the scan. The executor performs these workflows using state accumulated across tasks, allowing later actions to reuse objects that were observed or created earlier. The evaluator classifies execution outcomes and diagnoses failures; explicit control logic then determines whether to retry a task or generate a missing prerequisite. For each discovered form or request, \toolname{} also records its URL and the interaction trace through which it was reached. During vulnerability testing, the scanner first revisits the URL and replays the trace when direct navigation does not recover the artifact, enabling testing across stateful workflows such as stored XSS.

We evaluate \toolname{} against \empirical{10} commercial, open-source, and academic scanners and \empirical{two} agentic pentesting systems on \empirical{17} instances of \empirical{8} real-world web applications. We measure exploration through server-side code coverage, discovered form coverage, and vulnerable-endpoint coverage, and evaluate vulnerability detection for XSS and SQL injection. Across this benchmark, \toolname{} ranks first in code and form coverage on \empirical{11} application instances and reaches the largest number of known vulnerable endpoints. It reports \empirical{49} confirmed true positives, including \empirical{13} previously unknown vulnerabilities and \empirical{34} findings missed by every other tool. Among scanners that produce findings at scale, \toolname{} achieves the highest precision, with \empirical{23\%} of its reports confirmed as true positives compared with \empirical{13\%} for the strongest high-volume baseline. Its coverage is also distributed across the benchmark: \pentagi{} obtains \empirical{191} of its \empirical{199} unique forms from one application, whereas \toolname{} ranks first in code and form coverage on \empirical{11}/\empirical{17} instances. A component study identifies continuous task extraction as the largest contributor to coverage and measures the additional effects of visual grounding, retries, state tracking, and evaluator feedback.

To summarize, this paper makes the following contributions:

\begin{itemize}
    \item We introduce \toolname{}, a workflow-aware web scanner that integrates continuous task discovery and LLM-based workflow execution into an explicit scan-wide control architecture. The architecture maintains cross-task state, coordinates recovery, records reachability traces, and revisits discovered artifacts during vulnerability testing.

    \item We evaluate \toolname{} against \empirical{10} commercial, open-source, and academic scanners and \empirical{two} agentic pentesting systems on \empirical{17} instances of \empirical{8} real-world applications, measuring code, form, and vulnerable-endpoint coverage as well as vulnerability detection effectiveness.

    \item We study the contributions of continuous task extraction, visual grounding, task retries, inter-task state tracking, evaluator feedback, and model choice. Continuous task extraction provides the largest measured coverage contribution.

    \item \toolname{} ranks first in code and form coverage on \empirical{11} application instances, reaches the largest number of known vulnerable endpoints, and reports \empirical{49} confirmed vulnerabilities, including \empirical{13} previously unknown vulnerabilities.
\end{itemize}

\section{Background and Problem Statement}
\smallskip\noindent\textbf{Shortcomings of Task-driven Exploration.}
We briefly present crawler and task-driven exploration.

Traditional scanners, including the open-source \longzap{}, discover pages and inputs by following links and submitting forms using BFS, DFS, or randomized traversal. Although effective for simple applications, they struggle with complex workflows, conditional navigation, and dynamically generated states requiring specific interaction sequences~\cite{stafeev2024sok}. Task-driven scanners such as \yurascanner{} instead use LLMs for goal-oriented exploration. Rather than exhaustively following links, they derive high-level tasks (e.g., ``create an account'') from page content and structure, then select and execute human-like actions step by step to complete them.

Yet reaching deeper states does not solve black-box exploration. Existing task-driven approaches achieve substantially lower code coverage than classical crawlers because task-grounding and execution failures often negate their added depth, as we confirm empirically (\Cref{sec:evaluation}). Thus, increased reachability does not necessarily yield effective attack-surface coverage.

\smallskip\noindent\textbf{Crawling in Agentic Tools.}
To understand how crawling is handled in recent agentic web vulnerability scanners, we conducted a structured review of \empirical{eight} systems spanning academic prototypes, open-source frameworks, and commercial tools. Our analysis includes \empirical{three} open-source projects (PentAGI~\cite{PentAGI}, MetasploitMCP~\cite{metasploitMCP}, and hexstrike-ai~\cite{hexstrike-ai}), \empirical{two} academic systems described in the literature (PentestGPT~\cite{pentestgpt}, and PentestAgent~\cite{pentestagent}),  \empirical{one} commercial open source product (Pentest Copilot~\cite{pentestCopilot}), and \empirical{two} commercial closed source offerings (Aikido~\cite{aikido} and XBOW~\cite{xbow}).

Our review shows that, across these systems, LLMs are primarily used for orchestration and workflow control, while application exploration is delegated to traditional crawlers (e.g., Katana, Hakrawler, Skipfish, or Gospider), treated as a black-box capability, or omitted altogether. Consequently, their agentic capabilities operate primarily above or alongside the crawling layer rather than directly addressing scan-wide workflow discovery, execution recovery, and state-aware revisitation.

\smallskip\noindent\textbf{Research Questions.}
We evaluate \toolname{} as a complete scanner and examine the mechanisms underlying its behavior through the following research questions:

\smallskip\textit{RQ1: Attack-Surface Coverage.}
A scanner can test only the functionality it reaches. We measure exploration using server-side code coverage, discovered form coverage, and known vulnerable-endpoint coverage. Accordingly, we ask: \emph{How does \toolname{} compare with state-of-the-art scanners and agentic pentesting tools in reaching application code, forms, and vulnerable endpoints?}

\smallskip\textit{RQ2: Vulnerability Discovery.}
Coverage is security-relevant only when it exposes behavior that can be tested for vulnerabilities. We therefore ask: \emph{To what extent does \toolname{} discover true-positive vulnerabilities, including previously unknown vulnerabilities and findings missed by other scanners?}

\smallskip\textit{RQ3: Task-Execution Reliability.}
\longyurascanner{} is the closest prior task-driven scanner, but its generated tasks often fail because they are invalid, insufficiently grounded, or incorrectly executed. We therefore ask: \emph{How does \toolname{} compare with \longyurascanner{} in task validity, execution success, failure diagnosis, and recovery?}

\smallskip\textit{RQ4: Component Contributions.}
\toolname{} combines continuous task extraction, visual grounding, retries, inter-task state, and evaluator feedback. We therefore ask: \emph{How do these mechanisms and the choice of LLM affect exploration coverage and task execution?}

\section{Architecture of \toolname{}}

\noindent\textbf{Coordinated LLM Decisions and Scan-Wide Control:} 
\toolname{} is a closed-loop web scanner that separates application-specific semantic operations from scan-wide coordination. This separation follows the \emph{bounded-agency principle} introduced above: LLM-backed components generate candidate workflows, select browser actions, and assess execution outcomes, while explicit control logic applies scheduling, retry, state-management, and vulnerability-testing policies.
These responsibilities provide complementary capabilities. LLM-backed components interpret pages, actions, and workflow outcomes in the context of the application being scanned. The control loop maintains persistent scan-wide progress through task queues, inter-task state, retry budgets, and recorded reachability traces. The two layers communicate through explicit artifacts, including structured tasks, execution traces, evaluator feedback, state updates, and queue operations. 
In the remainder of this section, we first introduce the main components of \toolname{} (\Cref{sec:components_overview}). 
We then describe the scanning loop that coordinates them (\Cref{sec:scanning_loop}). 
Finally, we detail the task executor, task evaluator, task generator, and state-aware vulnerability detector (\Cref{sec:task_executor,sec:task_evaluator,sec:task_generator,sec:vulnerability_detection}).

\subsection{Components Overview}
\label{sec:components_overview}

\begin{figure}
  \centering
  \includegraphics[width=0.9\columnwidth]{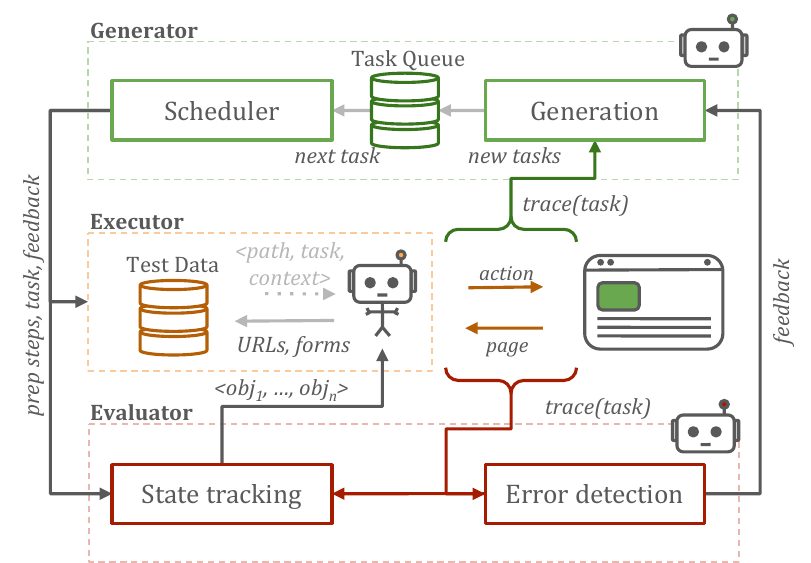}
  \caption{Overview of \toolname{} main loop.}
  \label{fig:overview_main_loop}
\end{figure}

At a high level, \toolname{} explores a web application by repeatedly identifying application workflows, executing them in the browser, evaluating whether execution succeeded, and testing the discovered attack surface in the application states where it was observed. 
The central abstraction in this process is a \emph{task}: a structured representation of an application workflow, such as creating a user in an administration panel or searching for an existing user.

Each task contains an \emph{action}, a \emph{CRUD type}, an \emph{object}, an optional \emph{modifier}, a \emph{website section}, and a natural-language \emph{objective}. 
This structure makes tasks more than free-form goals: \toolname{} uses these fields to deduplicate similar workflows, prioritize state-changing actions, track dependencies between tasks, and evaluate whether an execution achieved its intended objective.

The architecture has four components, which form the scanning loop that we present in the next section.

\smallskip\noindent\textbf{Task Generator.}
The generator infers workflows exposed by the application and maintains the task queue. 
Unlike approaches that extract tasks once from an initial crawl, \toolname{} continuously derives tasks from the pages and states reached during exploration. 
This allows the inferred workflow model to evolve as the scanner navigates the application, creates objects, changes configuration, or reaches functionalities that were not visible from the initial page.

\smallskip\noindent\textbf{Task Executor.}
The executor carries out tasks through browser interactions. 
Given a task, the current page, the previous execution steps, and the current application-state memory, it selects actions such as clicking, filling forms, scrolling, waiting, or stopping. 
The executor resembles an agentic browser at the level of a single workflow, but \toolname{} executes many workflows over the same application. 
Therefore, it must keep executions consistent across tasks: objects created or observed during one workflow should be reused by later workflows that read, update, or delete them.

\smallskip\noindent\textbf{Task Evaluator.}
The evaluator checks whether a task execution actually achieved its objective and whether it changed the application state. 
Its feedback is used both to update inter-task memory and to repair exploration. 
For example, if a deletion task fails because the target object does not exist, the evaluator can classify the failure as a missing precondition, enabling the generator to introduce a prerequisite creation task before retrying the deletion.

\smallskip\noindent\textbf{Vulnerability Detection.}
The vulnerability detector tests the URLs, forms, and HTTP requests discovered during exploration. 
Rather than treating these artifacts as stateless inputs, \toolname{} first revisits the URL of the page containing them. If the navigation fails, it replays the corresponding trace as a fallback.

\subsection{The Scanning Loop} 
\label{sec:scanning_loop}

\begin{algorithm}[t]
\caption{\toolname{} scanning loop}
\label{alg:scan-loop}
\small
\begin{algorithmic}[1]
\Require Seed URL $u_0$
\State $T \gets \textsc{Gen}.initTasks(u_0)$ \Comment{Task queue}
\State $A \gets \emptyset$                         \Comment{Artifacts: URLs, forms, requests, and traces}
\State $M \gets \emptyset$                         \Comment{Application-state memory}
\While{$T \neq \emptyset$ \textbf{and} timeout is False}
    \State $t \gets \textsc{Gen}.nextTask(T)$
    \State $\pi_t \gets \emptyset$ \Comment{Execution trace of $t$}
    \While{\textsc{Exec}.isTaskOver($t$, $\pi_t$) is False}
        \State $(a, p, n) \gets \textsc{Exec}.executeNextAction(t, \pi_t, M)$
        \State $\pi_t \gets \pi_t + \langle(a, p, n)\rangle$ \Comment{Update execution trace}
        \State $(u, f) \gets \textsc{Exec}.getPageArtifacts(p)$
        \State $A \gets A \cup \langle(u, f, \pi_t)\rangle$ \Comment{Store artifacts}
        \State $T \gets \textsc{Gen}.updateTasks(T, p)$
    \EndWhile
    \State $M \gets \textsc{Eval}.updateState(M, t, \pi_t)$
    \State $err \gets \textsc{Eval}.evaluateTask(t, \pi_t)$
    \If{$err$ is recoverable}
        \If{$err$ is missing data}
            \State $T \gets \textsc{Gen}.updateTasks(T, err)$
        \EndIf
        \State $T \gets \textsc{Gen}.rescheduleTask(T, t, err)$ 
    \EndIf
\EndWhile
\State $\textsc{VulnTests}(A)$ \Comment{Run all tests}
\State \Return vulnerability reports
\end{algorithmic}
\end{algorithm}

\Cref{alg:scan-loop} shows how \toolname{} coordinates task generation, task execution, evaluation, and vulnerability testing. 
The loop maintains three shared data structures: a task queue $T$, a set of discovered artifacts $A$, and an application-state memory $M$. 
The task queue drives exploration, the artifact set records the attack surface together with the traces needed to reach it, and the memory tracks objects observed or created across tasks.

\smallskip\noindent\textbf{(1) Task Queue Initialization.}
  Starting from the seed URL $u_0$, the generator executes a shallow crawl and derives an initial set of provisional tasks from the visible application state inserting them into $T$. 
  These tasks provide the starting point for exploration; subsequent pages and execution feedback may add more tasks to the queue as the scan progresses.

\smallskip\noindent\textbf{(2) Exploration.}
  The generator selects the next task $t$ from $T$, and the executor attempts to complete it through browser actions. 
  Each action extends the execution trace $\pi_t$ and may expose new URLs, forms, or HTTP requests. 
  \toolname{} stores each discovered artifact together with its page URL and the trace prefix through which it was observed.
  After each page transition, the generator also inspects the newly reached page and may add additional tasks to the queue.

\smallskip\noindent\textbf{(3) Evaluation and Recovery.}
  When the executor stops, the evaluator analyzes the trace $\pi_t$ and the resulting application state. 
  It first updates the memory $M$ to reflect objects that were created, modified, observed, or removed during the task. 
  It then determines whether the task succeeded or failed. 
  Unrecoverable failures, such as invalid tasks or application crashes, cause the task to be discarded. 
  Recoverable failures are fed back into the queue: wrong-action failures cause the task to be retried with evaluator feedback, while missing-data failures may cause the generator to create prerequisite tasks before the original task is rescheduled.
  
\smallskip\noindent\textbf{(4) Vulnerability Testing.}
  The exploration loop ends when the task queue is empty or the exploration time budget is exhausted.
  At that point, \toolname{} passes each recorded context in $A$ to the vulnerability-testing phase. 
  Each recorded context includes the artifact's page URL and discovery trace and is processed by the state-aware vulnerability detector described in \Cref{sec:vulnerability_detection}.

\subsection{Task Generator}
\label{sec:task_generator}

The task generator is responsible for discovering application workflows and managing the task queue. 
Unlike a one-shot task extractor of prior works, the generator operates throughout the scan: it adds tasks as new pages are reached, and uses evaluator feedback to repair exploration when a task fails because a prerequisite state is missing. 
Its role is therefore twofold: to expand the set of workflows exposed by the application, and to decide which one should be attempted next.

\subsubsection{Generation of Tasks and Deduplication}

We first detail the task generator because it defines the units of exploration and controls the task queue consumed by the rest of the loop. The generator creates tasks from three sources. 
First, during initialization, it derives provisional tasks from the seed URL $u_0$ and from up to \empirical{10} pages reachable from it via click actions using \textsc{initTasks}$(u_0)$.
Second, during exploration, it derives additional tasks from each newly reached page $p$ using \textsc{updateTasks}$(T,p)$. 
Third, when the evaluator reports a \emph{missing data} error, it may derive prerequisite tasks from the error context using \textsc{updateTasks}$(T,err)$. 
This allows the task queue to evolve with the explored application state, rather than being fixed after an initial crawl. 
The prompt used to generate tasks from page representations is shown in \Cref{img:prompt_task_generation}.

Generated tasks follow the structured task representation introduced earlier: each task includes an \emph{action}, an \emph{object}, an \emph{objective}, an optional \emph{modifier}, a \emph{CRUD type}, and a \emph{section}. 
The prompt also constrains task generation to remain within the scan scope, avoid cross-domain navigation, and prefer abstract workflow descriptions over hardcoded concrete values.

To avoid task explosion, the generator deduplicates newly generated tasks before inserting them into the queue. 
For state-changing tasks, namely \emph{create}, \emph{update}, and \emph{delete}, a new task is discarded if another task with the same \emph{object}, \emph{CRUD type}, \emph{modifier}, and \emph{section} already exists. 
For \emph{read} tasks, which may correspond to several distinct ways of viewing or searching the same object, the generator performs a similarity check against existing tasks for the same object or modifier using the prompt in \Cref{img:task_duplicate_detection}. 
A read task is inserted only if it exercises distinct website functionality, and \toolname{} keeps at most three read tasks per object--modifier pair.

\subsubsection{Task Queue Management and Scheduling}

The generator stores each task together with the context needed to execute it. 
In particular, if a task $t'$ is extracted from a page $p'$ reached by the action sequence $\langle a_1, a_2 \rangle$, the queue stores the pair $\langle t', \langle a_1, a_2 \rangle \rangle$. 
When $t'$ is later selected, the executor first replays these preparatory steps to restore the page and application state in which the task was discovered. 
Tasks generated from evaluator feedback, such as missing-data errors, are instead scheduled from the seed page when no reliable preparatory trace is available.

The queue is implemented as a priority queue. 
Tasks that have never been executed are prioritized first, so that exploration continues to expand before repeatedly retrying difficult workflows. 
Among tasks with the same execution status, the generator orders tasks by their CRUD type: \emph{create} tasks are scheduled before \emph{read}, \emph{update}, and \emph{delete} tasks. 
This ordering encourages \toolname{} to build application state before attempting workflows that depend on existing objects.

Evaluator feedback can modify this schedule. 
When a task fails because of missing data, the generator may enqueue prerequisite tasks and attach them as dependencies of the failed task. 
The original task is then retried only after the dependency tasks have been attempted. 
Tasks that fail because of recoverable execution problems, such as a wrong action, are rescheduled with evaluator feedback so that the executor can avoid the same mistake.

Tasks leave the queue when they complete successfully, fail with an unrecoverable error such as \emph{application error} or \emph{invalid task}, or exhaust the maximum number of execution attempts, which we set to three. 
Recoverable failures, including \emph{missing data}, \emph{wrong action}, and execution exceptions, are rescheduled subject to this retry limit.

\subsection{Task Executor}
\label{sec:task_executor}

The task executor is responsible for carrying out a task $t$ through browser interactions. 
At each step, it selects the next UI action based on the task objective, the current page, the actions already taken, and the current application-state memory. 
Thus, the executor makes local action-selection decisions, while the outer scanning loop remains responsible for scheduling tasks, retrying failures, and coordinating exploration.

\subsubsection{Execution Loop}

For each task $t$, the executor incrementally builds an execution trace $\pi_t$. 
At iteration $i$, the LLM receives the task description, the current page representation $p_i$, the history of prior steps $\{(p_1,a_1),\dots,(p_{i-1},a_{i-1})\}$, the current memory snapshot $M$, and, when applicable, evaluator feedback from a previous failed attempt. 
It then predicts one action $a_i$ from the supported action space. 
The loop terminates when the model emits \texttt{Stop} or when the execution reaches the maximum depth of 15 actions for a single task.

The executor is responsible for carrying out the selected task by choosing the next browser action needed to make progress. 
Workflow selection and scan prioritization remain responsibilities of the generator and the control loop.

\subsubsection{Action Consistency via Inter-Task Memory}

Executing one task resembles agentic browsing, but scanning a web application requires executing many related workflows over the same application. 
These workflows are not independent: one task may create, modify, or delete objects that later tasks must refer to consistently. 
For example, if \toolname{} creates a product named \(X\), a later task that edits or deletes a product should operate on \(X\), rather than inventing unrelated data.

To support this consistency, \toolname{} maintains an inter-task memory of application entities observed or created during exploration. 
Each entity has a \emph{type} (e.g., product, user, invoice) and a set of type-specific \emph{attributes} (e.g., name, price, identifier, or email address). 
After each task, the evaluator updates this memory by adding newly observed entities, modifying existing ones, or removing entities that no longer exist. 
The executor then receives the current memory snapshot when selecting future actions, allowing it to reuse concrete objects across workflows.

\subsubsection{Pages and Actions}

\begin{figure}[h]
    \centering
    \includegraphics[width=0.8\columnwidth]{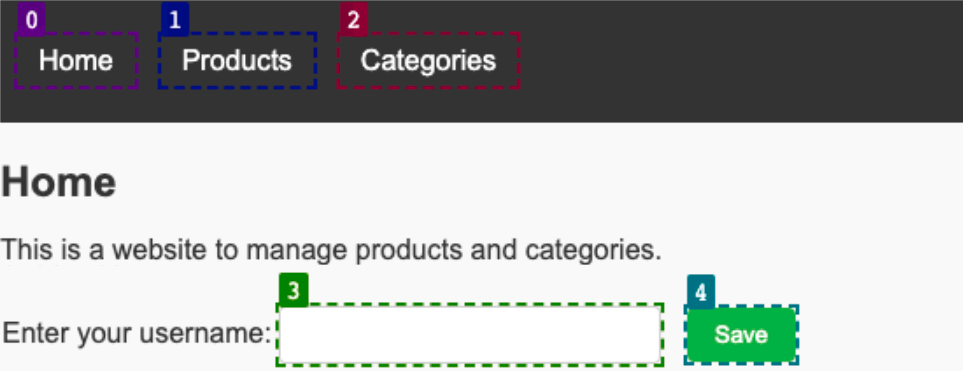}
    \caption{Screenshot with annotated elements and their IDs.}
    \label{fig:example-of-annotated-screenshot}

    \begin{lstlisting}[language=JSON, caption=Textual representation of elements and their IDs, label=lst:interactables]
[ {id: 0, element: "<div>Home</div>"}, 
  {id: 1, element: "<div>Products</div>"}, 
  {id: 2, element: "<div>Categories</div>"}, 
  {id: 3, element: "<input type='text'></input>"},
  {id: 4, element: "<input type='button'>Save</input>"} ]
    \end{lstlisting}
\end{figure}

The executor represents each page using both text and vision. 
The textual representation is a compact description of the page: it includes the page title, URL, and the visible interactable elements, each summarized by relevant HTML attributes such as \texttt{name}, \texttt{href}, \texttt{type}, and validation constraints. 
To capture visual context that may be absent from the DOM text, \toolname{} also provides a screenshot annotated with bounding boxes and unique element identifiers. 
The same identifiers appear in the textual representation and in the screenshot, allowing the model to refer unambiguously to page elements when selecting actions. 
\Cref{fig:example-of-annotated-screenshot} and \Cref{lst:interactables} show an example.

An action is a browser interaction that advances the current task objective. 
The executor supports standard actions such as clicking and filling forms, as well as actions needed for robust web interaction, including scrolling, refreshing, waiting, and explicit reasoning when the page state is ambiguous or an earlier action appears to have failed. 
The complete action space is shown in \Cref{tab:supported_actions}.

\begin{table}
  \centering
  \setlength{\tabcolsep}{4pt}
  \footnotesize
  \begin{tabular}{l p{0.75cm} p{5.3cm}}
    \toprule
    \textbf{Action} & \textbf{Param} & \textbf{Description} \\
    \midrule
    \texttt{Click} & \emph{id} & Click the element identified by \texttt{<ID>}. \\
    \texttt{Fill} & \emph{id}, \emph{value} & Populate one or more input fields identified by their \texttt{ID}s with the specified values. \\
    \texttt{Scroll} & \texttt{up} or \texttt{down} & Scroll the page vertically in the specified direction. \\
    \texttt{Enter} & -- & Press the Enter key. \\
    \texttt{Refresh} & -- & Reload the current page. \\
    \texttt{Wait} & -- & Pause execution for 5\,s to allow the page to load. \\
    \texttt{Reason} & -- & Summarize the current task state when progress is unclear or an action appears to have failed, and suggest a corrective next action. \\
    \texttt{Stop} & -- & Terminate the execution of the current task, optionally returning a natural-language answer if the task requires one. \\
    \bottomrule
  \end{tabular}
  \vspace{0.5\baselineskip}
  \caption{Supported action types, their parameters, and descriptions.}
  \label{tab:supported_actions}
\end{table}

\subsection{Task Evaluator}
\label{sec:task_evaluator}

The task evaluator analyzes the outcome of a completed task execution. 
Given a task $t$ and its execution trace $\pi_t$, the evaluator produces two outputs used by the rest of the scanning loop: an execution assessment and a memory update. 
The execution assessment determines whether the task succeeded and, if not, why it failed. 
The memory update records how the application state changed during the execution, so that later tasks can interact consistently with objects observed or created earlier.

\subsubsection{Error Detection}

The evaluator first determines whether the execution of $t$ achieved the intended objective. 
For successful executions, it reports completion to the generator. 
For failed executions, it returns an error type together with a concise natural-language explanation that can be used when retrying or repairing the task.

\toolname{} distinguishes five error types. 
Three of them typically indicate unrecoverable failures. 
An \emph{application error} means that the application crashed or returned an unexpected error page. 
An \emph{invalid task} means that the requested workflow does not exist in the current application context, such as trying to add a user on an application that does not support user creation. 
Finally, a \emph{forbidden action} indicates that the task requires an action outside the supported action space such as uploading a file. 
The remaining errors are recoverable signals for exploration. 
A \emph{missing data} error indicates that the task failed because a required precondition was absent, such as creating an invoice before any customer exists. 
A \emph{wrong action} error indicates that the executor chose an action sequence that prevented task completion. 

The evaluator uses a multimodal LLM to infer the execution status, classify the error when applicable, and generate the feedback text. 
The prompt includes the task objective, the execution trace, and the resulting page state; the template is shown in \Cref{img:prompt_task_evaluation}. 
This assessment makes failures explicit and actionable: instead of simply abandoning a failed task, \toolname{} can decide whether to retry it, discard it, or generate prerequisite tasks.

\subsubsection{Memory Tracking}

The evaluator also updates the application-state memory $M$. 
This update is based on what happened during the execution trace, rather than on the task objective alone. 
For example, a task whose objective is to create a user updates memory only if the trace indicates that the user was actually created; if the task failed, no such entity is added.

Concretely, the evaluator receives the task $t$, the trace $\pi_t$, and the memory state $M$ at the start of execution. 
It then returns a list of memory-update commands. 
Each command specifies an operation type (\emph{add}, \emph{modify}, or \emph{remove}), an entity type, and the relevant data points, such as a user name, product identifier, or invoice number. 
The scanning loop applies these updates to $M$ before scheduling subsequent tasks. 
As a result, later executions can refer to concrete application objects that were actually observed, created, modified, or deleted during exploration.

\subsection{State-Aware Vulnerability Detection}
\label{sec:vulnerability_detection}

The workflow-based exploration phase gives \toolname{} two advantages for vulnerability detection. 
First, it exposes URLs, forms, input fields, and browser requests that are reachable only after multi-step workflows. 
Second, for each discovered artifact, it records its page URL and the execution trace through which it was originally observed. The trace provides a best-effort way to revisit the discovery context but may not reproduce the same application state.
During testing, \toolname{} first revisits the recorded page URL and, if the required artifact is unavailable, attempts to replay the corresponding trace instead of invoking the LLM again. %

This trace information is the bridge between exploration and testing. 
Rather than treating discovered artifacts as stateless inputs, \toolname{} tests them in the context in which they were found. 
Without this context, artifacts exposed only after object creation, dynamic UI interaction, role-specific navigation, or other state-changing actions may be missed or tested in the wrong state.
The same mechanism is used differently for XSS and SQLi: for XSS, traces support both injection and later rediscovery of stored payloads; for SQLi, traces provide deeper stateful requests to the SQLi engine.

\subsubsection{XSS Detection}

\toolname{} detects XSS vulnerabilities in two phases: payload injection, 
and execution detection.

For URLs, \toolname{} injects payloads one query parameter at a time, revisiting the injected URLs through the browser and checking for the execution of the payload.

For forms, \toolname{} first revisits the page where the form was discovered. 
If the form is present, \toolname{} fills its inputs and submits the form through the browser; if no submit button is available, it invokes \texttt{form.submit()}. 
This browser-based strategy preserves application-managed state, including cookies, JavaScript-generated fields, and fresh security tokens such as CSRF tokens.

Some forms are available only after dynamic UI interactions or after reaching a specific workflow state. 
If a discovered form is not present after direct navigation, \toolname{} applies the trace fallback described above before attempting the injection. This allows \toolname{} to test dynamically generated and workflow-dependent forms that would be missed by a generic crawl.

To keep testing tractable while preserving coverage, \toolname{} prioritizes inputs likely to carry attacker-controlled text, such as \texttt{text}, \texttt{textarea}, \texttt{password}, and \texttt{search} fields, before testing lower-priority inputs such as \texttt{hidden}, \texttt{radio}, \texttt{checkbox}, \texttt{select}, and \texttt{file}. 
Payloads are instantiated from the XSS payload templates used by \longblackwidow{}~\cite{blackwidow}.

For detection, \toolname{} does not rely on substring matching in HTML responses. 
Such matching can report false positives when a payload is reflected but not executed, and false negatives when the application rewrites the payload before it reaches the browser. 
Instead, \toolname{} performs detection in the rendered browser state. 
Most payload templates call a controlled JavaScript \emph{trap} function with a unique identifier; when the trap is invoked, the identifier links the execution event to the payload, parameter, form, input field, and task trace that produced it. 
For payload templates that inject DOM attributes instead, \toolname{} uses \emph{trap} DOM properties, which are inserted in the DOM tree when the injection is successful.

\toolname{} performs browser-based detection at two points. 
First, it observes the page searching for executions of the trap function or payload properties immediately after each injected URL or form submission, covering reflected XSS. 
Second, after an XSS testing session, it revisits the discovered pages directly and checks whether previously injected payloads execute. If direct navigation does not recover a required artifact, \toolname{} falls back to replay its recorded task trace  rather than re-running the LLM-based task executor.
This second pass detects stored XSS payloads that resurface only in later application states.

\subsubsection{SQLi Detection}

For SQLi, \toolname{} uses its task-driven exploration to surface state-dependent HTTP requests and delegates payload generation and vulnerability detection to \sqlmap{}. 
During exploration, \toolname{} records the network requests generated by browser interactions with discovered URLs and forms. 
These requests inherit the application state established by the task executor, including authenticated sessions, workflow-dependent parameters, and requests reachable only after multi-step interactions.

After exploration, \toolname{} extracts candidate endpoints from the recorded traffic, retaining requests that expose at least one testable parameter. 
To avoid redundant testing, candidates are deduplicated by HTTP method, URL, and parameter names, ignoring differences in parameter values. 
The resulting requests are passed to \sqlmap{}, together with the session information required to preserve authentication. 
\sqlmap{} then performs parameter selection, payload generation, DBMS-specific testing, and response analysis.

\subsection{Implementation}
\label{sec:implementation}

We implemented \toolname{} in Node.js. The scanner uses Puppeteer~\cite{puppeteer:online} to drive browser interactions, collect page representations, capture screenshots, and record network traffic during task execution. LLM components are implemented using LangChain~\cite{langchain:online}, which we use to structure prompts, parse model outputs, and connect the generator, executor, and evaluator to the scanner’s explicit control loop.

The implementation exposes the underlying LLM through a replaceable backend interface. The generator, executor, and evaluator communicate with the model through structured prompts and parseable outputs, while scheduling, retry, state-management, and testing policies are implemented separately from the model backend. This modularity permits different models to be evaluated within the same architecture, although their outputs affect subsequent scan states and the resulting scans remain probabilistic. The prompts used by the main components are reported in \Cref{appendix:prompts}.

\section{Evaluation}
\label{sec:evaluation}
We evaluate \toolname{} following these three principles. First, \emph{realism}: we evaluate \empirical{17} real-world application instances with complex, stateful workflows. Second, \emph{comparability}: XSS and SQLi have long provided common ground for evaluating black-box scanners~\cite{kals2006secubat,eots}, while Black Widow and Black Ostrich use XSS specifically to determine whether improved exploration yields additional vulnerabilities~\cite{blackwidow,blackostrich}. We therefore fix these classes across \empirical{12} state-of-the-art commercial, open-source, academic, and agentic scanners to isolate exploration effectiveness from detector breadth. Third, \emph{security relevance}: we measure code, form, and vulnerable-endpoint coverage, manually validate reported vulnerabilities, and analyze task executions to explain why \toolname{} succeeds or fails.

After the experimental setup
(\Cref{sec:experiment_setup}), we answer our RQs
(\Cref{sec:cov_evaluation,sec:vulnerability_evaluation,sec:effectiveness_vs_yurascanner}) and present our ablation study (\Cref{sec:ablation}).

\subsection{Experimental Configuration}
\label{sec:experiment_setup}

\subsubsection{Benchmark} 

\begin{table}
\centering
\footnotesize
\begin{tabular}{ l l r l}
\toprule
\textbf{Name} & \textbf{Version} & \textbf{GitHub $\star$} & \textbf{Category} \\
\midrule
\dolibarrname   &   16.0.1 & 6.4K  & Vulnerable \\
                &   21.0.0 &       & Latest \\
\forkcmsname    &   5.10.0 & 1.2K  & Vulnerable\\
                &   5.12.0 &       & Latest \\
\limesurveyname &   2.72.3 & 3.2K  & Vulnerable \\
                &  3.17.13 &       & Vulnerable \\
                &   3.21.1 &       & Vulnerable\\
                &   6.12.2 &       & Latest \\
\microwebername &    1.3.0 & 3.3K  & Vulnerable \\
                &   2.0.19 &       & Latest \\
\prestashopname &    2.1.0 & 8.7K  & Vulnerable \\
                &    3.0.2 &       & Latest \\
\rosariosisname &    8.9.4 & 587   & Vulnerable \\
                &   12.2.2 &       & Latest \\
\showdocname    &   2.10.2 & 12.6K & Vulnerable \\
                &    3.3.1 &       & Latest \\
\midrule
\wordpressname  &    6.7.2 & 20.4K & Popular \\
\bottomrule
\end{tabular}
\vspace{0.5\baselineskip}
\caption{Web applications used in the evaluation.}
\label{tab:testbed}
\end{table}

We evaluate scanners on real-world applications because \toolname{} targets realistic application logic, including authenticated areas, state-dependent workflows, and multi-step interactions. Synthetic ``fire ranges,'' such as XBOW~\cite{xbow_benchmark} and Google's Firing Range~\cite{google_firing_range}, isolate payload testing but use small, ad-hoc applications with limited navigation and state exploration. Likewise, widely used intentionally vulnerable applications such as WackoPicko~\cite{eots} no longer capture the complexity of modern applications. Neither setting therefore supports a meaningful evaluation of the exploration problem targeted by \toolname{}.

We design the benchmark around complementary coverage metrics. Following prior work, server-side code coverage and discovered form coverage measure exploration breadth~\cite{blackwidow,stafeev2024yurascanner}. Because these aggregate metrics can overstate useful exploration (a scanner may execute many lines or discover many forms without reaching security-relevant functionality) we additionally measure \emph{vulnerable-endpoint coverage}: whether it interacts with endpoints known to expose XSS or SQLi, which have long provided common ground for evaluating black-box scanners~\cite{kals2006secubat,eots}. This metric connects aggregate breadth to security-relevant application behavior.

Two metrics determine our application selection. Measuring server-side code coverage requires attributing executed lines to scanner requests; we therefore use PHP, whose synchronous execution model and XDebug support precise per-request line coverage. Node.js/V8 instead report process- or isolate-level coverage; equivalent attribution generally requires request isolation, engine modifications, or source-to-source instrumentation, the latter adding execution overhead and measuring transformed code~\cite{xdebug_coverage,v8_coverage,nodejs_coverage}. Vulnerable-endpoint coverage requires real applications with known security targets; we therefore draw candidates from CVEFixes~\cite{bhandari2021:cvefixes} (v1.0.7), retain PHP projects affected by known SQLi or stored or reflected XSS vulnerabilities, and rank them by reported CVEs and GitHub popularity.

We manually validated candidate vulnerabilities using public exploit sources and reports, retaining only applications where the vulnerable behavior could be triggered through the web interface. We subsequently excluded Pimcore because only \toolname{} could interact with its JavaScript-managed interface, making the comparison unrepresentative. This process yielded \empirical{four} applications with XSS and \empirical{four} with SQLi. Including a recent patched version when available produced \empirical{16} instances: \empirical{nine} vulnerable and \empirical{seven} patched. Adding \wordpressname{} as a popular application brought the total to \empirical{17} instances, summarized in \Cref{tab:testbed}.

The selected applications also cover modern web technologies, including JS-heavy front ends, SPAs, and APIs. \showdocname{} is an SPA with an API-centric backend, while JS/TS accounts for \empirical{20--43}\% of the codebase in \microwebername{}, \prestashopname{}, and \limesurveyname{}, among others.

\subsubsection{Compared Web Scanners} 

\begin{table}
    \centering
    \footnotesize
    \begin{tabular}{lll}
        \toprule
        \textbf{Scanner} & \textbf{Abbrev.} & \textbf{Type} \\
        \midrule
        \longcomscannerone{} & \comscannerone{} & Commercial \\
        \longcomscannertwo{} & \comscannertwo{} & Commercial \\
        \longcomscannerthree{} & \comscannerthree{} & Commercial \\
        \longcomscannerfour{} & \comscannerfour{} & Commercial \\
        \midrule
        \longzap{} & \zap{} & Open source \\
        \longarachni{} & \arachni{} & Open source \\
        \longwapiti{} & \wapiti{} & Open source \\
        \midrule
        \longblackwidow{} & \blackwidow{} & Academic \\
        \longblackostrich{} & \blackostrich{} & Academic \\
        \longyurascanner{} & \yurascanner{} & Academic \\
        \midrule
        \pentestgpt{} & \shortpentestgpt{} & Agentic \\
        \pentagi{} & \shortpentagi{} & Agentic \\
        \bottomrule
    \end{tabular}
    \vspace{0.5\baselineskip}
    \caption{Web application scanners used in the evaluation.}
    \label{tab:webscanners}
\end{table}

We compare \toolname{} against scanners that can be evaluated in the same black-box setting. 
A scanner is included if it satisfies three requirements. 
First, it must run fully automatically from a seed URL and, when needed, credentials, without interactive guidance from a human operator. 
This removes interactive human choices as an experimental confounder, although it does not eliminate model-induced nondeterminism within LLM-based agents.
Second, it must support XSS and SQLi detection, which are the vulnerability classes considered in our evaluation. 
Third, it must be usable for controlled experiments under a fixed time budget; scanners that require one-off manual operation or impose prohibitive per-scan costs are unsuitable for the systematic comparison required by our RQs.

We assembled the candidate pool from four categories: commercial, open-source, academic, and agentic tools. For the last category, we surveyed \empirical{eight} recent LLM-based or agentic web testing tools identified through GitHub search and academic literature. Applying the criteria removes most of these tools: MetasploitMCP~\cite{metasploitMCP}, and hexstrike-ai~\cite{hexstrike-ai}, and Pentest Copilot~\cite{pentestCopilot} rely on human-in-the-loop operation, while Aikido~\cite{aikido} and XBOW~\cite{xbow} are impractical because of per-scan pricing: €3,500 and \$4,000\footnote{Price from June 2026} per single scan respectively. PentestAgent~\cite{pentestagent} is fully automated but focuses on known-exploit reproduction using external intelligence rather than behavior-based web application exploration, and therefore offers no comparable baseline for our coverage and vulnerability-discovery RQs. The only tools that satisfy all criteria are \pentestgpt{} (\shortpentestgpt{})~\cite{pentestgpt} and \pentagi{} (\shortpentagi{})~\cite{PentAGI}.

From the commercial domain, we adopt four popular scanners, here we redact their names to preserve anonymity: \longcomscannerone{} (\comscannerone{}), \longcomscannertwo{} (\comscannertwo{}), \longcomscannerthree{} (\comscannerthree{}) and \longcomscannerfour{} (\comscannerfour{}).
From open-source tools, we include \longzap{} (\zap{}), \longwapiti{} (\wapiti{}), and \longarachni{} (\arachni{}). From prior academic work, we include \longyurascanner{} (\yurascanner{}), \longblackwidow{} (\blackwidow{}), \longblackostrich{} (\blackostrich{}); and from the agentic survey above, \pentestgpt{} (\shortpentestgpt{})~\cite{pentestgpt} and \pentagi{} (\shortpentagi{})~\cite{PentAGI}.

In total, we select \empirical{12} representative scanners as summarized in \Cref{tab:webscanners}. These comparisons assess the end-to-end effectiveness of complete scanner implementations under a common black-box setting. We examine the contributions of individual mechanisms within \toolname{} separately in RQ4.

\subsubsection{Scan Configuration}
\label{sec:scan_config}

We ran all scanners under a common black-box configuration. All open-source applications and scanners were installed in Docker containers. Commercial scanners are cloud-hosted, so we exposed the target containers to the public Internet to ensure direct access.

To make comparisons as fair as possible, all scanners received the same seed URL(s), credentials when authentication was required, vulnerability classes, and maximum runtime. 
All scans were restricted to XSS and SQLi testing and were limited to \empirical{24} hours. 
When a scanner did not natively support a time limit, we enforced the same timeout by externally terminating the scan.

We standardized authentication across tools. For scanners with login-workflow support, we provided scripted login sequences, reusing the same Selenium script when possible. For scanners without native authentication support, we authenticated externally and supplied the resulting session cookies. When supported by the scanner, we enabled session detection and re-authentication.

Scanner configuration options differ across tools, so exact uniformity is not always possible. 
When a scanner exposed additional options relevant to crawling or vulnerability testing, we selected the closest configuration to our evaluation setting: authenticated black-box scanning, restricted to XSS and SQLi, under the same time budget.

\toolname{} runs exploration and vulnerability testing sequentially, so we divide its \empirical{24}-hour budget into two phases of at most \empirical{12} hours each.
Exploration ends when the task queue is empty or after \empirical{12} hours; tasks still queued at that point are not executed.
XSS and SQLi testing then starts immediately on the artifacts recorded so far and is terminated after at most \empirical{12} hours.

For agentic scanner prompts we used the developer provided example prompts adjusted to include the correct seed url and credentials. We also removed instructions on out of scope vulnerabilities detection.

\subsubsection{Metrics and Data Collection}
\label{sec:data_collection}

We collect three coverage metrics: server-side line coverage, discovered form coverage, and vulnerable endpoint coverage. The first two measure exploration breadth, while the third measures whether exploration reaches security-relevant functionality:

\smallskip\noindent\textbf{Code Coverage:} We collect server-side code coverage using the XDebug interface of the PHP interpreter. For each HTTP request issued during a scan, we record the executed PHP lines and aggregate them per scanner and application. This gives us a scanner-independent measure of how much server-side application logic each tool exercises.

\smallskip\noindent\textbf{Form Coverage:} We measure form coverage by collecting the HTML forms observed during each scan. Forms are identified by their sets of inputs, which allows us to compare forms across scanners even when URLs or concrete values differ. Because some applications generate highly dynamic forms, we cluster near-duplicate forms that differ by a single input field, as described in \Cref{sec:cov_evaluation}.

For commercial scanners, in-browser traces are not available. To collect forms consistently across all tools, we intercept inbound and outbound HTTP traffic with \texttt{mitmproxy} and extract forms from HTML response bodies. To capture forms generated dynamically by JavaScript, we inject a lightweight script into HTML responses. The script uses \texttt{MutationObserver} to detect forms added to the DOM and reports them to a centralized collection endpoint. This gives all scanners the same measurement pipeline for form coverage, including cloud-based commercial scanners.

\smallskip\noindent\textbf{Vulnerable-Endpoint Coverage:} We measure vulnerable-endpoint coverage by manually identifying the endpoints associated with the validated vulnerabilities in our benchmark. 
During each scan, we check whether the scanner has issued an HTTP request towards these endpoints.

\subsubsection{Model Selection}
\label{sec:model_selection}

\toolname{} treats the underlying LLM as a replaceable backend: the generator, executor, and evaluator interact with the model through structured prompts, while scheduling, retry, state-management, and testing policies are implemented independently of the model backend. For the main evaluation, we instantiate these LLM-backed components with \texttt{gpt-4.1}.

We selected this model through a preliminary comparison focused on the capability most directly needed by \toolname{}: choosing correct browser actions from multimodal page representations. We considered both proprietary and open vision-language models subject to realistic deployment constraints. In these experiments, \texttt{gpt-4.1} provided the strongest overall trade-off between action-selection, multimodal support, context length, cost, and reproducibility. We therefore use it for powering \toolname{} and for all the other LLM-powered scanners, and report the detailed open-source model comparison in \Cref{appendix:os_models}.

\subsection{RQ1: Coverage Evaluation}
\label{sec:cov_evaluation}

We evaluate whether \toolname{}'s task-driven exploration reaches attack surface that existing scanners miss. We use the three metrics introduced in \Cref{sec:data_collection}: server-side line coverage, discovered forms, and vulnerable-endpoint coverage. The first two measure exploration breadth, while the third checks whether this breadth reaches functionality where known vulnerabilities can actually be triggered.

\smallskip\noindent\textbf{Exploration Breadth:} \toolname{} achieves the strongest overall breadth across the benchmark. We aggregate per-app rankings for each metric and report the top three in \Cref{tab:coverage_results_top2}; the full results are reported in Appendix~\Cref{tab:coverage_results}.
For server-side code coverage, \toolname{} ranks first on \empirical{11} of \empirical{17} application instances. The next closest scanner, \comscannerfour{}, ranks first on \empirical{four}. For form coverage, \toolname{} again ranks first on \empirical{11} instances, compared with \empirical{six} for \comscannerfour{} and \empirical{five} for \zap{}.
These per-application results show that \toolname{}'s coverage advantage is distributed across the benchmark rather than confined to a single target. \toolname{}'s repeated lead across both code and form coverage is consistent with the intended effect of its closed-loop exploration: reaching application states that are not exposed by ordinary crawling alone.

\smallskip\noindent\textbf{Security-Relevant Reach:} Breadth is useful for vulnerability scanning only when it includes security-relevant functionality. We therefore measure whether each scanner reaches the manually validated vulnerable endpoints in our benchmark.

\toolname{} reaches \empirical{10} vulnerable endpoints, compared with \empirical{five} for \zap{} and \empirical{four} for \comscannerfour{}, the closest baselines. Thus, our additional coverage is not only larger in aggregate; it includes more of the functionality where vulnerabilities can be tested.

\begin{table}[t!]
\centering
\setlength{\tabcolsep}{2.5pt} %
\footnotesize
\begin{tabular}{l|rrr|rrr|rrr}
                   & \multicolumn{3}{c|}{\textbf{\toolname}} & \multicolumn{3}{c|}{\textbf{\comscannerfour}} & \multicolumn{3}{c}{\textbf{\zap}} \\
    \textbf{Web App}            & \textbf{F}                              & \textbf{LoC}           &\textbf{E} & \textbf{F}                           & \textbf{LoC} & \textbf{E} & \textbf{F} & \textbf{LoC} & \textbf{E}\\
\midrule
\dolibarr          & \cellcolor{green!30}2  & 2K                        & \cellcolor{blue!30}1/1 & \cellcolor{green!30}2   & 2K                       & \cellcolor{blue!30}1/1 & \cellcolor{green!30}2   & \cellcolor{yellow!50}3K   & \cellcolor{blue!30}1/1  \\
\dolibarrlatest    & 306                    & 166K                      & -   & 177                     & 107K                     & -   & 492 & 231K & -   \\
\forkcms           & \cellcolor{green!30}30 & 53K                       & 0/1 & 23                      & \cellcolor{yellow!50}54K & 0/1 & 14                      & 43K                       & 0/1  \\
\forkcmslatest     & 36                     & 59K                       & -   & \cellcolor{green!30}40  & \cellcolor{yellow!50}64K & -   & 18                      & 27K                       & -   \\
\limesurveyvtwo    & \cellcolor{green!30}63 & \cellcolor{yellow!50}44K  & 0/1 & 15                      & 22K                      & 0/1 & 10                      & 15K                       & 0/1  \\
\limesurveyvthreea & \cellcolor{green!30}62 & \cellcolor{yellow!50}52K  & \cellcolor{blue!30}2/2 & 15                      & 28K                      & 0/2 & 35                      & 36K                       & \cellcolor{blue!30}2/2  \\
\limesurveyvthreeb & \cellcolor{green!30}93 & \cellcolor{yellow!50}54K  & \cellcolor{blue!30}2/3 & 32                      & 31K                      & 0/3 & 21                      & 27K                       & 0/3  \\
\limesurveylatest  & \cellcolor{green!30}85 & \cellcolor{yellow!50}59K  & -   & 41                      & 41K                      & -   & 3                       & 10K                       & -   \\
\microweber        & \cellcolor{green!30}23 & \cellcolor{yellow!50}58K  & \cellcolor{blue!30}3/3 & \cellcolor{green!30}23  & 50K                      & 2/3 & 11                      & 37K                       & 1/3  \\
\microweberlatest  & \cellcolor{green!30}22 & \cellcolor{yellow!50}56K  & -   & 9                       & 42K                      & -   & 17                      & 48K                       & -   \\
\prestashop        & 10                     & 35K                       & 0/1 & 11                      & \cellcolor{yellow!50}48K & 0/1 & \cellcolor{green!30}16  & 48K                       & 0/1  \\
\prestashoplatest  & 8                      & 38K                       & -   & 7                       & \cellcolor{yellow!50}58K & -   & \cellcolor{green!30}13  & 44K                       & -   \\
\rosariosis        & \cellcolor{green!30}80 & \cellcolor{yellow!50}19K  & \cellcolor{blue!30}1/1 & 5                       & 4K                       & 0/1 & 51                      & 11K                       & 0/1  \\
\rosariosislatest  & 45                     & \cellcolor{yellow!50}20K  & -   & 6                       & 3K                       & -   & 46                      & 9K                        & -   \\
\showdoc           & \cellcolor{green!30}1  & \cellcolor{yellow!50}4K   & \cellcolor{blue!30}1/1 & \cellcolor{green!30}1   & 2K                       & \cellcolor{blue!30}1/1 & \cellcolor{green!30}1   & 2K                        & \cellcolor{blue!30}1/1  \\
\showdoclatest     & \cellcolor{green!30}1  & \cellcolor{yellow!50}3K   & -   & \cellcolor{green!30}1   & 2K                       & -   & \cellcolor{green!30}1   & 1K                        & -   \\
\wordpress         & 84                     & \cellcolor{yellow!50}109K & -   & \cellcolor{green!30}121 & 97K                      & -   & 56                      & 52K                       & -    \\
\bottomrule                                                                                                                                                           
\end{tabular}%
\vspace{0.5\baselineskip}
\caption{Unique lines of code (LoC), forms (F), and vulnerable endpoints (E) for the top three scanners by first-place count.}
\label{tab:coverage_results_top2}
\end{table}

\begin{figure}
    \centering
    \includegraphics[width=\columnwidth]{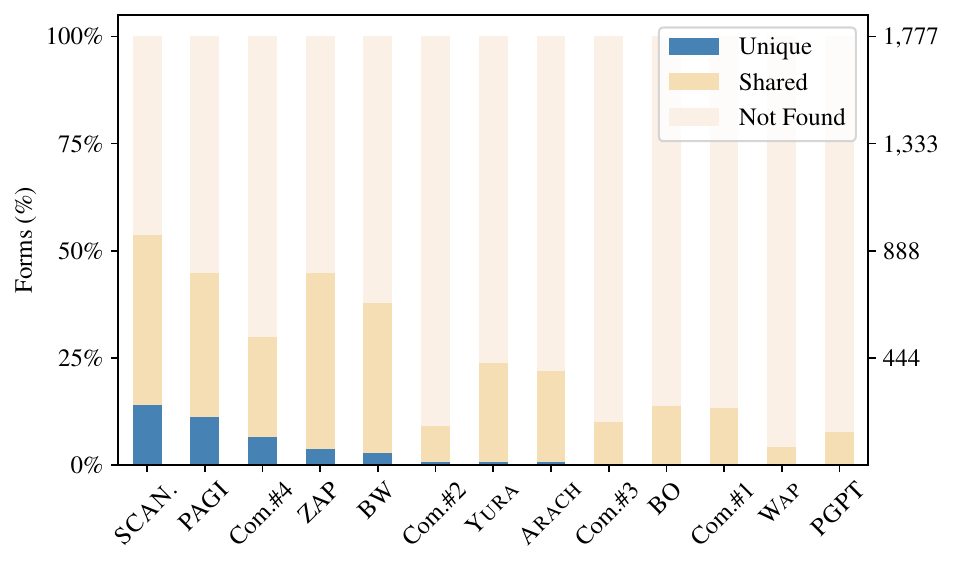}
    \caption{Unique attack surface of scanners.}
    \label{fig:comp-us-vs-others-forms}
\end{figure}

\smallskip\noindent\textbf{Unique Attack Surface:} We next measure how much testable input surface is unique to each scanner. We focus on forms because they are the main artifacts used by scanners to inject payloads and trigger vulnerabilities: a form that is not discovered is usually an input surface that goes untested. \Cref{fig:comp-us-vs-others-forms} compares each scanner's discovered forms against the union of forms discovered by all tools.

Across the benchmark, all scanners together discover \empirical{1,777} distinct forms. \toolname{} discovers \empirical{248} forms that no other scanner finds, about \empirical{14\%} of the total. The next closest scanner is \pentagi{}, with \empirical{199} unique forms (\empirical{11\%}) with a caveat that most (191 out of 199) were found in a single application; among commercial scanners, the strongest is \comscannerfour{}, with \empirical{117} unique forms (\empirical{7\%}).

These unique forms represent testable attack surface that would be absent without \toolname{}. Together with vulnerable-endpoint coverage, this shows that \toolname{} does not merely execute more requests: it exposes additional input-points that other scanners fail to reach.

\begin{resultbox}

    \subsubsection*{Results - Coverage (RQ1)}

    \toolname{} provides the strongest coverage among the evaluated scanners: it ranks first in code coverage on \empirical{11}/\empirical{17} instances, first in form coverage on \empirical{11}/\empirical{17} instances, reaches the most vulnerable endpoints (\empirical{10}/\empirical{14}), and contributes the largest number of unique forms (\empirical{248}). These results show that \toolname{} can translate deeper reachability into broader and more security-relevant attack-surface coverage.

\end{resultbox}
 
\subsection{RQ2: Vulnerability Evaluation}

\label{sec:vulnerability_evaluation}

We next evaluate whether \toolname{}'s additional attack-surface coverage translates into confirmed vulnerabilities. 
We manually validate all reports and analyze three aspects: TP results, uniqueness, and reporting precision.

\smallskip\noindent\textbf{Confirmed Vulnerabilities:} Across all scanners, we validate \empirical{73} distinct TP vulnerabilities. \toolname{} discovers \empirical{49} of them, more than any individual baseline and more than the \empirical{39} discovered by the other scanners collectively. The strongest individual baseline, \arachni{}, discovers \empirical{21} TPs, followed by \zap{} with \empirical{17}. 

\toolname{} has the largest number of unique findings, discovering \empirical{34} TPs that no other scanner reports. This shows that its additional coverage translates into vulnerabilities that are missed by existing tools, not merely into rediscovery of the same issues. \Cref{tab:vul_detection_1vsall} provides the per-application breakdown.

\smallskip\noindent\textbf{Nature of \toolname{}'s Findings:} We manually reviewed the \empirical{49} TPs reported by \toolname{} against vulnerability records, release notes, changelogs, issue trackers, and patch commits. 

We found \empirical{seven} vulnerabilities with assigned CVEs and \empirical{28} additional vulnerabilities that had already been fixed in newer versions, with a further \empirical{one} accepted as a valid application feature by the developers. The remaining \empirical{13} are previously unknown and were hereby distributed: \forkcms{} (2), \forkcmslatest{} (3), \limesurveyvtwo{} (2), \limesurveyvthreea{} (2), \limesurveyvthreeb{} (2), \limesurveylatest{} (1), \dolibarrlatest{} (1). 

\empirical{10} of these previously unknown findings are high severity stored XSS and only \empirical{one} is medium, and \empirical{two} are low under the CVSS v3.1 severity bands~\cite{CVSSv31E54:online}. This distribution matches the design goal of \toolname{}: stored XSS often requires creating or modifying attacker-controlled data in one workflow and later reaching a different workflow where that data is rendered. 

We notified developers of all findings; \empirical{eight} have been patched, \empirical{five} have been repeatedly ignored.

\smallskip\noindent\textbf{Reporting Precision:} We finally evaluate whether \toolname{}'s higher yield comes at the cost of noisier reports. Precision is the fraction of reports confirmed as TPs. We also report the post-deduplication ratio, i.e., the fraction of reports that remain after grouping duplicate reports of the same underlying vulnerability.

\Cref{tab:scanner_performance} shows that \toolname{} has the best precision among high-volume scanners. \zap{} and \comscannerfour{} report \empirical{592} and \empirical{309} findings, but only \empirical{17} and \empirical{8} are confirmed TPs, yielding \empirical{3\%} precision for both. \toolname{} reports fewer findings, \empirical{217}, but confirms \empirical{49} TPs, yielding \empirical{23\%} precision. \arachni{}, the next strongest high-volume scanner, confirms \empirical{21} TPs out of \empirical{156} reports (\empirical{13\%}).

\toolname{} also has the highest post-deduplication ratio among high-volume scanners: \empirical{32\%} of its reports remain after deduplication, compared with \empirical{10\%} for \zap{}, \empirical{6\%} for \comscannerfour{}, and \empirical{20\%} for \arachni{}. Thus, its reports are less dominated by repeated instances of the same underlying issue. Some low-volume scanners achieve higher apparent precision, but they report too few findings to be comparable discovery baselines. For example, \blackwidow{} and \yurascanner{} achieve \empirical{100\%} precision, but report only \empirical{5} and \empirical{2} findings, respectively.

\begin{table}
    \footnotesize
    \begin{tabular}{l|r r|r r r}
        \toprule
        \textbf{Tool} & \textbf{Prec.} & \textbf{Ded. cost} & \textbf{Tot.} & \textbf{Tot. Ded.} & \textbf{TP} \\
        \midrule
        \zap & 3\% & 10\% & 592 & 60 & 17 \\
        \comscannerfour & 3\% & 6\% & 309 & 20 & 8 \\
        \rowcolor{gray!15}\toolname{} & 23\% & 32\% & 217 & 70 & 49 \\
        \arachni & 13\% & 20\% & 156 & 31 & 21 \\
        \midrule
        \wapiti & 29\% & 29\% & 21 & 6 & 6 \\
        \comscannerone & 35\% & 59\% & 17 & 10 & 6 \\
        \comscannertwo & 0\% & 100\% & 7 & 7 & 0 \\
        \blackwidow & 100\% & 100\% & 5 & 5 & 5 \\
        \shortpentestgpt & 50\% & 100\% & 4 & 4 & 2 \\
        \shortpentagi & 33\% & 100\% & 3 & 3 & 1 \\
        \comscannerthree & 67\% & 67\% & 3 & 2 & 2 \\
        \yurascanner & 100\% & 100\% & 2 & 2 & 2 \\
        \blackostrich & 0\% & 100\% & 1 & 1 & 0 \\
        \bottomrule
    \end{tabular}
    \vspace{0.5\baselineskip}
    \caption{Scanner performance sorted by reported vulnerabilities: Precision (TP/Tot), Deduplication, and finding volume.}
    \label{tab:scanner_performance}
\end{table}

\begin{resultbox}

    \subsubsection*{Results - Detection (RQ2)}

    \toolname{} discovers the largest number of confirmed vulnerabilities: \empirical{49} of the \empirical{73} TPs found across the benchmark, including \empirical{34} that no other scanner reports. Of these \empirical{49} findings, \empirical{13} appear to be previously unknown, and \empirical{10}/\empirical{13} are high severity, dominated by stored XSS. Among high-volume scanners, \toolname{} also has the highest precision (\empirical{49}/\empirical{217}, \empirical{23\%}) and the highest post-deduplication ratio (\empirical{32\%}), showing that its higher yield does not come simply from reporting more noise.

\end{resultbox}

\begin{table}[t]
\centering
\setlength{\tabcolsep}{5pt} %
\footnotesize
\begin{tabular}{ll|rrr|rrr}

    \toprule
 &  & \multicolumn{3}{c|}{\textbf{\toolname{}}} & \multicolumn{3}{c}{\textbf{All others}} \\
\textbf{Web App} & \textbf{Vuln} & \textbf{Tot} & \textbf{TP} & \textbf{U} & \textbf{Tot} & \textbf{TP} & \textbf{U} \\
\midrule
\rowcolor{gray!15}\dolibarrlatest    & XSS  & 2   & 2  & 2 & 2   & 1  & 1 \\
                                     & SQLi & -   & -  & - & 3   & -  & - \\

\rowcolor{gray!15}\dolibarr          & XSS  & -   & -  & - & -   & -  & - \\
                                     & SQLi & 1   & 1  & - & 8   & 1  & - \\
\rowcolor{gray!15}\forkcmslatest     & XSS  & 8   & 3  & 2 & 11  & 1  & - \\
                                     & SQLi & -   & -  & - & 24  & -  & - \\
\rowcolor{gray!15}\forkcms           & XSS  & 102 & 16 & 7 & 151 & 14 & 5 \\
                                     & SQLi & 4   & 1  & 1 & 97  & -  & - \\
\rowcolor{gray!15}\limesurveylatest  & XSS  & 1   & 1  & 1 & 3   & 2  & 2 \\
                                     & SQLi & 1   & -  & - & 1   & -  & - \\
\rowcolor{gray!15}\limesurveyvtwo    & XSS  & 16  & 7  & 7 & 1   & -  & - \\
                                     & SQLi & -   & -  & - & 1   & -  & - \\
\rowcolor{gray!15}\limesurveyvthreea & XSS  & 8   & 6  & 5 & 6   & 2  & 1 \\
                                     & SQLi & 1   & 1  & 1 & 6   & -  & - \\
\rowcolor{gray!15}\limesurveyvthreeb & XSS  & 8   & 5  & 5 & 1   & 1  & 1 \\
                                     & SQLi & -   & -  & - & -   & -  & - \\
\rowcolor{gray!15}\microweberlatest  & XSS  & 1   & 1  & - & 52  & 5  & 4 \\
                                     & SQLi & 2   & -  & - & -   & -  & - \\
\rowcolor{gray!15}\microweber        & XSS  & 52  & 4  & 2 & 301 & 5  & 3 \\
                                     & SQLi & 1   & -  & - & 2   & -  & - \\
\rowcolor{gray!15}\prestashoplatest  & XSS  & -   & -  & - & 2   & -  & - \\
                                     & SQLi & -   & -  & - & 39  & -  & - \\
\rowcolor{gray!15}\prestashop        & XSS  & -   & -  & - & 1   & 1  & 1 \\
                                     & SQLi & -   & -  & - & -   & -  & - \\
\rowcolor{gray!15}\rosariosislatest  & XSS  & -   & -  & - & 111 & -  & - \\
                                     & SQLi & -   & -  & - & -   & -  & - \\
\rowcolor{gray!15}\rosariosis        & XSS  & 1   & 1  & 1 & 284 & 5  & 5 \\
                                     & SQLi & -   & -  & - & 4   & -  & - \\
\rowcolor{gray!15}\showdoclatest     & XSS  & -   & -  & - & -   & -  & - \\
                                     & SQLi & 1   & -  & - & -   & -  & - \\
\rowcolor{gray!15}\showdoc           & XSS  & -   & -  & - & -   & -  & - \\
                                     & SQLi & 5   & -  & - & 7   & 1  & 1 \\
\rowcolor{gray!15}\wordpress         & XSS  & 2   & 0  & - & 2   & 0  & - \\
                                     & SQLi & -   & -  & - & -   & -  & - \\
\midrule
Total &  & 217 & 49 & 34 & 1.120 & 39 & 24 \\
\bottomrule
\end{tabular}
\vspace{0.5\baselineskip}
\caption{Vulnerability detection results. Tot: Total vulnerabilities reported, TP: True Positives, U: Unique vulnerabilities found by one scanner and not by others.}
\label{tab:vul_detection_1vsall}
\end{table}

\subsection{RQ3: Task-Execution Reliability}
\label{sec:effectiveness_vs_yurascanner}

\smallskip\noindent\textbf{Task Execution at Scale:} Before comparing against \longyurascanner{}, we first summarize \toolname{}'s task execution behavior across the full benchmark. \toolname{} generated \empirical{5,197} tasks, of which \empirical{4,108} were fully executed (completed or fully retried) before the exploration timeout. Among executed fully tasks, \empirical{2,956} completed successfully (\empirical{71.9\%}), while \empirical{1,152} failed. Re-execution recovered \empirical{124} initially failed tasks, but with diminishing returns: success rates dropped from \empirical{62.81\%} on the first attempt to \empirical{18.60\%} on the second and \empirical{7.71\%} on the third. These reduced success rates support limiting re-execution to three attempts, which recovers transient or dependency-related failures without allowing difficult tasks to dominate the scan.

\smallskip\noindent\textbf{Comparison with \longyurascanner{}:} We compare \toolname{} with \longyurascanner{}, the closest prior task-driven scanner, to evaluate whether \toolname{} improves task-driven exploration itself, not only the final coverage. We manually inspected a random sample of tasks executions across \empirical{five} applications, sampling \empirical{15\%} of tasks executed per application for each tool. For each sampled task, a human expert determined whether the first execution achieved the task objective and, for failed executions, assigned a failure cause.

\toolname{} completes a larger fraction of sampled tasks: \empirical{84}/\empirical{135}, compared with \empirical{32}/\empirical{77} for \longyurascanner{}. More importantly, the failures have different causes. \longyurascanner{}'s failures are dominated by \texttt{invalid task} errors, where the generated objective does not correspond to functionality available in the application. Such failures cannot be repaired by better action selection alone. By contrast, \toolname{}'s failures are more often recoverable execution issues, such as \texttt{wrong action} or \texttt{missing dependency}, which can be addressed through feedback, retrying, or prerequisite task generation.
We provide a detailed breakdown of the failure types in \Cref{sec:detailed_labelling}.

\Cref{tab:errors_labels_dicrepancies} analyzes the evaluator failure label used for the recovery process in the \empirical{47} cases where both the human and \toolname{} labelled a task as failed. The evaluator is not perfect, but its errors mostly involve semantically close failure categories, such as confusing a missing dependency with a wrong action. This is sufficient for exploration because both cases still provide actionable feedback to the scheduler or task generator. 

\begin{resultbox}
    \subsubsection*{Results - Task-Execution Reliability (RQ3)}
    \toolname{} executes task-driven workflows more reliably than \longyurascanner{} in the manually inspected sample, completing \empirical{84}/\empirical{135} tasks compared with \empirical{32}/\empirical{77}. Its failures are also more actionable: \longyurascanner{} is dominated by invalid or out-of-scope tasks, whereas \toolname{} more often fails through recoverable execution issues. 

\end{resultbox}

\subsection{RQ4: Ablation Study}

\label{sec:ablation}

Our ablations show that \toolname{}'s gains are not merely a consequence of using a strong LLM: continuous task extraction is the main architectural driver, while visual grounding and task re-execution provide additional benefits. Conversely, disabling feedback on retries partially increases coverage through tasks extracted from erroneous states, suggesting that evaluator guidance trades incidental exploration for more goal-directed recovery. Finally, open models can drive the same architecture, albeit with reduced coverage.

We study three hypotheses on \empirical{five} applications (\microweber{}, \limesurveyvtwo{}, \rosariosis{}, \prestashop{}, and \forkcms{}): (1) how \toolname{}'s individual components affect exploration, (2) whether screenshots improve the execution of a fixed task set, and (3) whether the architecture remains effective with self-hosted LLMs. For the component analysis, we disable one component per run; for the vision analysis, we remove screenshots and re-execute the tasks produced by the vision-enabled baseline; and for the model analysis, we replace \texttt{gpt-4.1} with \texttt{qwen-3-VL-32B} and \texttt{ministral-3-14B}. Full details are in \Cref{appendix:ablation}.

\smallskip\noindent\textbf{(1) Components.} Disabling continuous task extraction reduces the generated task set by \empirical{82.51\%} and code and form coverage by \empirical{23.63\%} and \empirical{22.41\%}, respectively, confirming that workflows exposed during exploration account for substantial additional attack surface. Disabling task re-execution reduces form coverage by \empirical{13.81\%} and code coverage by \empirical{1.68\%}, showing that retries primarily help discover additional input-bearing functionality. Conversely, removing the evaluator's feedback from re-executions increases code and form coverage by \empirical{3.93\%} and \empirical{8.55\%}. We speculate that uninformed retries reach erroneous states and error-handling functionality from which additional tasks are extracted. Thus, the higher coverage partly reflects incidental exploration, while evaluator feedback keeps re-executions focused on recovering from the diagnosed failure. We present a solution to this tension in \Cref{sec:discussion}.

\smallskip\noindent\textbf{(2) Vision:} Removing screenshots reduces successful task executions by an average of \empirical{15.17\%}. Vision achieves higher code coverage on all five applications and higher form coverage on three. For task execution, excluding task generation, the text-only configuration is approximately \empirical{27.9\%} cheaper, exposing a trade-off between cost and execution reliability.

\smallskip\noindent\textbf{(3) Model Backend:} \texttt{gpt-4.1} achieves the highest code coverage on four of five applications. The closest self-hosted alternative, \texttt{ministral-3-14B}, averages \empirical{12.10\%} lower code coverage and \empirical{6.01\%} lower form coverage, while nevertheless attaining the highest form coverage on three applications. Thus, model quality affects exploration, but \toolname{} is not tied to a proprietary backend.

\begin{resultbox}
    \subsubsection*{Results - Component Contributions (RQ4)}
    Continuous task extraction is the dominant measured contributor to coverage. Re-execution and visual grounding provide additional benefits, while state tracking is inconclusive and evaluator feedback trades exploration breadth for focused recovery. Self-hosted models remain viable, although with lower overall coverage.
\end{resultbox}

\section{Discussion}
\label{sec:discussion}
We now discuss the main lessons of our work and its limitations.

\smallskip\noindent\textbf{Cross-Application Exploration and Task Reliability:} Our experiments show that \toolname{} performs consistently across applications rather than deriving its aggregate advantage from a single application. It ranks first in code and form coverage on \empirical{11}/\empirical{17} instances, whereas \pentagi{} obtains \empirical{191} of its \empirical{199} unique forms from one application. The task-level analysis provides complementary evidence about workflow execution: \toolname{} completes \empirical{84}/\empirical{135} manually inspected tasks, compared with \empirical{32}/\empirical{77} for \longyurascanner{}, and its remaining failures more often correspond to recoverable execution errors than to invalid tasks. These results show that \toolname{} combines broad coverage across the benchmark with reliable execution of application-specific workflows.

\smallskip\noindent\textbf{Coverage Becomes Vulnerability Discovery:} The additional coverage found by \toolname{} is security-relevant. \toolname{} discovers \empirical{49} of the \empirical{73} TP vulnerabilities found across all scanners, including \empirical{34} findings missed by every other tool and \empirical{13} previously unknown vulnerabilities. This is especially important for stored XSS, where the injection point and the rendering point often occur in different workflows. These vulnerabilities are difficult to expose with stateless testing or shallow crawling because the scanner must create or modify data, preserve the resulting state, and later revisit the page where the payload is rendered. \toolname{}'s workflow-capable exploration directly targets this requirement.

\smallskip\noindent\textbf{Contribution of Components and Model Capabilities:}
The component study identifies continuous task extraction as the largest contributor to coverage, while re-execution provides additional gains, particularly in form discovery. Visual grounding improves execution reliability: removing screenshots reduces successful task executions by \empirical{15.17\%}. The model comparison further shows that self-hosted models can operate through the same component interfaces, although with moderately lower coverage than \texttt{gpt-4.1}.

The ablation of evaluator's feedback reveals a trade-off between focused recovery and exploration breadth. With feedback, a retry is directed toward correcting the diagnosed failure and completing the original task. Without it, retries are more likely to enter error-handling, partially completed, or otherwise unintended states. Although these states may not help complete the original task, they can expose additional application behavior from which the generator extracts new tasks, thereby increasing coverage. A natural improvement is therefore to preserve diagnostic feedback for task recovery while also forwarding newly reached erroneous states to the generator as exploration inputs. This would retain focused re-execution without discarding the additional exploration opportunities exposed by failed attempts. The ablation concerns the diagnostic feedback supplied to retries; execution-outcome classification and the surrounding retry and state-management logic remain active.

\smallskip\noindent\textbf{Cost and Deployment:} We estimate from logged token counts that running \toolname{} cost approximately \empirical{1k} USD in OpenAI API usage. Because our institutional keys lacked detailed billing, this worst-case estimate excludes savings from prefix and response caching. Self-hosted models can reduce API costs, but introduce a trade-off among model capability, cost, and scan depth: stronger models improve reliability and reduce wasted exploration, whereas cheaper models may require lower coverage or longer runtimes. Reducing cost while preserving task reliability remains future work.

\smallskip\noindent\textbf{Limitations:} Our testbed includes modern, JavaScript-heavy front ends, ranging from the API-centric SPA \showdocname{} to JS-heavy applications such as \limesurveyname{}, \microwebername{}, and \prestashopname{}. The use of PHP is an evaluation choice, not a limitation: \toolname{} operates entirely in black-box mode. We selected PHP because XDebug provides per-request line coverage, whereas runtimes such as Node.js/V8 expose coverage at the process or isolate level and require modifying the source code of the engine for request attribution~\cite{xdebug_coverage,v8_coverage,nodejs_coverage}. Finally, we focus on XSS and SQLi because they have long provided common ground for evaluating black-box scanners~\cite{kals2006secubat,eots}. Evaluating \toolname{} on additional vulnerability classes remains future work.

\section{Related Work}

\smallskip\noindent\textbf{Black-box Scanning:}
Improving automated black-box scanning is a common objective shared by several prior works. SecuBat~\cite{kals2006secubat} combined crawling with vulnerability testing, Enemy of the State~\cite{eots} inferred state machines to reach deeper application states, \jaek~\cite{jaek} incorporated JavaScript events into navigation, Black Widow introduced randomized BFS exploration, and Black Ostrich~\cite{blackostrich} used SAT solving to improve form submission. These systems improve how a crawler traverses and interacts with an application. \yurascanner{} instead introduced task-driven exploration, deriving workflows from an initial shallow crawl and executing them through LLM-selected browser actions. \toolname{} extends this direction by interleaving task generation with navigation: newly reached states produce additional workflows, execution outcomes inform recovery, and discovered artifacts remain connected to the traces required for subsequent vulnerability testing.

\smallskip\noindent\textbf{LLMs for Black-box Testing:} 
LLMs have sparked growing interest in their application to web vulnerability detection. Prior work includes academic systems such as PentestGPT~\cite{pentestgpt}, open-source frameworks like PentAGI~\cite{PentAGI}, and commercial tools such as Aikido~\cite{aikido}. Across these works, LLMs are primarily used to coordinate existing scanners or reason over known vulnerability information, while core components such as crawling and endpoint discovery rely on traditional techniques or external intelligence. In contrast, this paper focuses on the fundamental problem of attack surface discovery in black-box web applications, proposing an LLM-based scanner that directly addresses endpoint, form, and URL discovery and achieves coverage and vulnerability detection rates exceeding those of state-of-the-art scanners. 

\smallskip\noindent\textbf{Other Scanning Approaches:}
Complementary to black-box techniques are grey-box approaches, which rely on access to server-side code for vulnerability detection. Examples include \evocrawl~\cite{evocrawl} and \spiderscents~\cite{olsson2024spider}. In contrast, our approach requires no server access test applications. Nonetheless, our agent-based navigation could be extended to incorporate feedback from the server-side.

\smallskip\noindent\textbf{Dynamic Security Testing:}
Our approach falls under dynamic security testing~\cite{felderer2016security}, which include dynamic taint analysis~\cite{lekies201325,kirchner2024dancer}, code instrumentation~\cite{pellegrino2017deemon}, execution trace analysis~\cite{wang2011shop,pellegrino2014toward}, and others~\cite{felderer2016security}. These techniques target the detection of specific classes of vulnerabilities, while our work focuses on exploring the attack surface itself, which is an orthogonal goal that can enhance the overall effectiveness of dynamic testing by enabling deeper and more comprehensive interaction with the application.

\smallskip\noindent\textbf{LLM for Browsing:}
Our method automates browser interactions through LLMs similarly to existing academic ~\cite{Deng2023Mind2WebTA,Zhou2023WebArenaAR,He2024WebVoyagerBA} and industry~\cite{BrowserUse} projects. 
These, only help in the execution of user-defined tasks. Our work differs in that, we automate the entire exploration process of web applications, generating, executing and evaluating tasks without requiring any user inputs.

\section{Ethical Considerations}
This work introduces a new web scanner, involving real-world applications and commercial tools, and discovered previously-unknown vulnerabilities. 

\smallskip\noindent\textbf{Local Testing} 
To avoid any risk of substantial HTTP traffic to external websites or users, all applications were deployed locally, ensuring that no external systems were affected.

\smallskip\noindent\textbf{Vulnerability Disclosure:} Across all scanners, our evaluation produced \empirical{73} manually confirmed TP vulnerabilities. Before initiating disclosure, we performed due diligence to filter out developer-acknowledged or publicly documented issues. This process left \empirical{23} TP vulnerabilities that needed disclosure. Of these \empirical{13} vulnerabilities were discovered by \toolname{}, as discussed in \Cref{sec:vulnerability_evaluation}.

We disclosed these \empirical{23} vulnerabilities to the affected projects: \textit{Dolibarr}, \textit{ForkCMS}, \textit{LimeSurvey}, and \textit{Microweber} through the appropriate project-specific channels (incl. GitHub security advisories, security contacts, issue trackers when security reporting was unavailable, and direct email). Each report described the issue, affected version information, reproduction steps, and the potential security impact. We give maintainers a reasonable remediation window before public release of technical details. After the initial report, we send reminders to non-responsive projects and offer clarification or reproduction assistance when requested.

\empirical{11} out of \empirical{23} vulnerabilities were patched with \empirical{four} CVEs assigned. For the remaining \empirical{12}, developers have not responded despite repeated reminders.

\smallskip\noindent\textbf{Commercial Tools:} All interactions with commercial web application scanners were conducted within the terms of use. We did not attempt to circumvent any operational or licensing restrictions.

\section{Conclusion}
We presented \toolname{}, a workflow-aware LLM scanner integrating continuous task extraction and execution with scan-wide state, recovery, and trace-aware vulnerability testing. Across \empirical{17} instances of \empirical{8} real-world applications and against \empirical{10} conventional scanners and \empirical{two} agentic pentesting systems, \toolname{} ranks first in code and form coverage on \empirical{11}/\empirical{17} instances, reaches the most known vulnerable endpoints, and contributes the most unique forms. It reports \empirical{49} confirmed vulnerabilities, including \empirical{34} missed by every other scanner and \empirical{13} previously unknown findings. Ablations identify continuous task extraction as the primary coverage driver, with re-execution and visual grounding providing additional benefits, demonstrating that workflow-aware, scan-wide exploration exposes stateful attack surface missed by existing scanners.

\section*{Acknowledgments}
This paper was edited for grammar and light style polishing using Grammarly and ChatGPT.

\bibliographystyle{IEEEtran}
\bibliography{bibliography}

\newpage
\appendices

\clearpage

\section{Ablation Study}
\label{appendix:ablation}
This section examines how \toolname{}'s individual components and parameters contribute to its effective exploration of the application logic. We organize the analysis into three studies: we first ablate \toolname{}'s core components, then assess the contribution of visual inputs, and finally investigate whether the underlying LLM can be replaced with self-hosted, open-source alternatives. 

We conducted all experiments on \empirical{five} applications from our benchmark. Each experiment executed a complete scan with \toolname{} in which a single component or parameter is modified while all remaining settings are kept identical to the main evaluation. To precisely quantify the effect of each component, we report the server-side code coverage and discovered form coverage achieved by each variant, comparing them with the results of the baseline configuration from~\Cref{sec:cov_evaluation}. Because each run modifies a single variable, the difference in coverage between a variant and the unablated baseline is the direct contribution of that variable. Where informative, we complement these metrics with details on the scanner's execution, such as the number of generated and completed tasks.

\subsection{Components Ablation}
\label{sec:module_ablation}
\begin{table*}[!ht]
    \centering
    \setlength{\tabcolsep}{4.5pt} %
    \footnotesize
    \begin{tabular}{l|rrrr|rrrr|rrrr|rrrr|rrrr}
    \toprule
         & \multicolumn{4}{c}{\textbf{Baseline}} & \multicolumn{4}{c}{\textbf{No cont. tasks}} & \multicolumn{4}{c}{\textbf{No re-executions}} & \multicolumn{4}{c}{\textbf{No state tracking}} & \multicolumn{4}{c}{\textbf{No feedback}} \\    
        \textbf{Application} & \textbf{T} & \textbf{E} & \textbf{F} & \textbf{LoC} & \textbf{T} & \textbf{E} & \textbf{F} & \textbf{LoC} & \textbf{T} & \textbf{E} & \textbf{F} & \textbf{LoC} & \textbf{T} & \textbf{E} & \textbf{F} & \textbf{LoC} & \textbf{T} & \textbf{E} & \textbf{F} & \textbf{LoC} \\
        \midrule
        \microweber & 336 & 229 & 23 & 58K\cellcolor{yellow!50} & 66 & 50 & 19 & 50K & 278 & 174 & \cellcolor{green!30}27 & 56K & 301 & 166 & 24 & 48K & 381 & 234 & 25 & 55K \\
        \limesurveyvtwo & 227 & 168 & 63 & 44K\cellcolor{yellow!50} & 21 & 17 & 27 & 24K & 157 & 109 & 54 & 37K & 156 & 121 & \cellcolor{green!30}72 & 42K & 262 & 192 & 65 & 43K \\
        \rosariosis & 419 & 212 & 80 & 19K & 69 & 31 & 58 & 14K & 446 & 278 & 20 & 18K & 513 & 288 & 76 & 20K & 519 & 285 & \cellcolor{green!30}91 & \cellcolor{yellow!50}20K \\
        \prestashop & 88 & 60 & 10\cellcolor{green!30} & 35K & 29 & 19 & 9 & 34K & 74 & 59 & 10\cellcolor{green!30} & \cellcolor{yellow!50}41K & 87 & 52 & 9 & 35K & 85 & 70 & 10\cellcolor{green!30} & 41K \\
        \forkcms & 194 & 156 & 35 & 53K & 36 & 33 & 35 & 37K & 160 & 126 & 36 & 54K & 205 & 159 & 40 & 54K & 198 & 149 & 41\cellcolor{green!30} & \cellcolor{yellow!50}55K \\ 
        \bottomrule
    \end{tabular}
    \vspace{0.5\baselineskip}
    \caption{Performance of \toolname{} with specific modules disabled. For each application we report the number of generated (T) and successfully executed (E) tasks alongside the form (F) and code coverage metrics (LoC).}
    \label{tab:module_ablation}
\end{table*}

In this section we assess the net contributions of \empirical{four} key components of the \toolname{} architecture: continuous task extraction, task re-execution, state tracking and evaluator feedback.  
Baseline and results are displayed in~\Cref{tab:module_ablation}.
 
\subsubsection{Without continuous tasks extraction} 
In this experiment, we disabled the continuous extraction of tasks from visited pages, leaving \toolname{} to execute only the tasks derived from its initial shallow crawl or from missing dependency data errors. In this configuration, \toolname{} generates only \empirical{221} tasks, an \empirical{82.51\%} reduction from the baseline, of which \empirical{150} complete successfully, yielding an average completion rate accross applications of \empirical{71.76\%}. The effect on coverage is the largest of all our ablations: on average, code and form coverage drop by \empirical{23.63\%} and \empirical{22.41\%}, respectively. The large drops in coverage identify live task extraction as a key driver of \toolname{}'s effective exploration, with the initial crawl alone leaving much of each application's functionality unexplored.

\subsubsection{Without task re-execution}
To evaluate the effect of re-executing failed tasks, we set \toolname{}'s task retry budget to \empirical{0}. In this configuration, \toolname{} generated \empirical{1115} tasks and achieved a completion rate of \empirical{70.57\%}, slightly above the baseline's \empirical{68.27\%}. Coverage, however, suffered: on average, code coverage dropped by \empirical{1.68\%} and form coverage by \empirical{13.81\%}. The seemingly higher completion rate does not indicate improved effectiveness; it is an artifact of the smaller task pool, which excludes some failure-prone tasks. Unlike the ablated variant, the baseline continues to generate new tasks from failed task traces. Because these derived tasks exercise features closely related to their failed parents, they may run into the same issues that blocked the original attempts, which lowers the baseline's overall completion rate. The coverage gap, in turn, shows that these additional tasks are not wasted effort: despite their lower success rate, they still contribute to exploration.

\subsubsection{Without state tracking}
\toolname{} adds, removes, and edits structured objects in a dictionary to keep track of the application state. In this scenario, we turned off the memory update step, leaving \toolname{}'s memory empty throughout its execution while keeping all prompts that require the state to be present unchanged. The results are inconclusive: on a per-application average, \toolname{} without memory executes \empirical{2.96\%} fewer lines of code but, at the same time, finds \empirical{3.58\%} more forms.

\subsubsection{Without evaluator feedback}
When a task fails, \toolname{} passes the evaluator's reasoning about the failure to the retry attempt, to steer it toward successful completion. Without feedback, \toolname{} generates more tasks (\empirical{1445} vs \empirical{1264}) and achieves a slightly higher completion rate (\empirical{69.44\%} vs \empirical{68.27\%}). Coverage improves as well: code coverage increases by~\empirical{3.93\%} and form coverage by~\empirical{8.55\%}. We speculate that uninformed retries take different execution paths, reaching new states and error-handling functionality from which new tasks are extracted and executed; thus, the higher coverage is indicative of further incidental exploration. On the other hand, when evaluator feedback is enabled, \toolname{} re-executes tasks, focusing on recovering from the specific failure observed in the previous execution of the task.

\subsection{Vision Capabilities}
\label{appendix:vision_capabilities}

Vision was disabled by removing screenshots from page representations, forcing the agent to rely exclusively on textual information extracted from the DOM.

To control experimental cost and isolate the role of vision during task execution, we reused the set of tasks generated during the vision-enabled experiments described in \Cref{sec:experiment_setup} and re-executed them using the vision-less configuration. This design evaluates how well \toolname{} can execute and validate previously discovered tasks without visual grounding, while substantially reducing the number of LLM tokens required. Results are summarized in~\Cref{tab:vision_ablation}.

Disabling vision consistently reduced the number of successfully executed tasks across all applications, with an average decrease of \empirical{15.17\%}. Importantly, this outcome holds despite an experimental setup that favors the vision-less configuration: both configurations were subject to the same timeout to ensure fairness with other scanners, yet the vision-enabled \toolname{} must allocate part of this budget to task generation, whereas the vision-less version exclusively performs task execution and can therefore attempt more executions.

Despite this advantage, the vision-enabled configuration achieved higher code coverage in all \empirical{five} applications and higher form coverage in \empirical{three}, with one additional tie observed for \prestashop. For these applications, additional execution time without vision did not translate into improved coverage, indicating that visual grounding contributes more to reliable task execution and effective exploration than execution volume alone.

Finally, we consider cost. Excluding task generation, running \toolname{} with vision on these five applications required approximately \empirical{198.4} USD, compared to \empirical{142.86} USD without vision (\empirical{-27.9\%}). Overall, vision incurs higher cost but yields more reliable task execution and stronger coverage under realistic time constraints. When execution time is strictly limited, vision provides a favorable trade-off; when time is abundant, increased execution volume may partially offset the absence of visual inputs, albeit with reduced robustness.

\begin{table*}[!ht]
    \centering
    \setlength{\tabcolsep}{5pt} %
    \footnotesize
    \begin{tabular}{lr|rrrr|rrrrrrrr}
    \toprule
        \multicolumn{2}{c}{\textbf{Application}} & \multicolumn{4}{c}{\textbf{With vision}} & \multicolumn{6}{c}{\textbf{Without vision}} \\    
        \textbf{Name} & \textbf{Tasks} & \textbf{Exec.} & \textbf{Steps} & \textbf{F} & \textbf{LoC} & \textbf{Exec.} & \textbf{$\Delta$ Exec. \%} & \textbf{Steps} &\textbf{$\Delta$ Steps \%} & \textbf{F} & \textbf{$\Delta$ F \%} & \textbf{LoC} & \textbf{$\Delta$ Loc \%} \\
        \midrule
        \microweber & 336 & 229 & 2597 & \cellcolor{green!30}23 & \cellcolor{yellow!50}58K & 187 & -18.34\% & 3296 & 26.92\% & 21 & -8.7\% & 53K & -8.69\% \\
        \limesurveyvtwo & 227 & 168 & 1738 & \cellcolor{green!30}63 & \cellcolor{yellow!50}44K & 127 & -24.40\% & 2465 & 41.83\% & 55 & -12.7\% & 39K & -12.18\%\\
        \rosariosis & 419 & 212 & 2091 &\cellcolor{green!30}80 &\cellcolor{yellow!50}19K & 181 & -14.62\% & 2658 & 27.12\% & 76 & -5.00\% &  16K & -12.52\%\\
        \prestashop & 88 & 60 & 700 &\cellcolor{green!30}10 & \cellcolor{yellow!50}35K & 57 & -5.00\% & 636 & -9.14\% & \cellcolor{green!30}10 & 0.00\% & 35K & -0.49\%\\
        \forkcms & 194 & 156 & 1359 & 35 & \cellcolor{yellow!50}53K & 135 & -13.46\% & 1675 & 23.25\% & \cellcolor{green!30}36 & 2.86\% & 52K & -2.05\%\\
        \bottomrule
    \end{tabular}
    \vspace{0.5\baselineskip}
    \caption{Performance of \toolname{} with/without vision, reporting successful executions, steps, and form (F) and code (LoC) coverage.}
    \label{tab:vision_ablation}
\end{table*}

\subsection{Open Source Models}
\label{appendix:os_models}

To assess whether \toolname{} can benefit from open-source, self-hosted LLMs, we performed two complementary comparisons.

Before running the main evaluation, we first tested open-source vision-language models that could be deployed on a single NVIDIA A100 40GB GPU. 
Specifically, we compared Gpt-4.1 against Qwen2.5-VL-7B~\cite{Bai2025Qwen25VLTR} and Google's Gemma3-4B~\cite{Kamath2025Gemma3T}. 
This preliminary study focused on the capability most directly required by \toolname{} during exploration: selecting the correct browser action from a multimodal page representation. 
The open-source models consistently underperformed in this setting. 
We therefore used Gpt-4.1 for the main evaluation, despite its higher API cost, because it provided the best trade-off among action-selection reliability, multimodal support, context length, deployment cost, and reproducibility.

After completing the main experiments, we further assessed whether this choice remained competitive against newer and larger open-source models. 
We carried out this second study in December 2025 using widely adopted models available on Hugging Face~\cite{HuggingF48:online}. 
We surveyed recent releases from three prominent model providers: Qwen, Mistral, and Google. 
From each provider, we selected the largest vision-capable model that could be deployed within the memory limits of \empirical{four} NVIDIA L40 GPUs. 
Under these constraints, our final selection comprised Qwen3-VL-32B~\cite{qwen3technicalreport}, Ministral3-14B~\cite{mistrala74:online}, and Gemma3-27B~\cite{Kamath2025Gemma3T}.

We deployed all models using the \texttt{vLLM} framework~\cite{Kwon2023EfficientMM} and exposed them to \toolname{} through OpenAI-compatible APIs. 

During these experiments, we observed that the chat template of Gemma3-27B enforces strict alternation between `\texttt{System}`,`\texttt{User}' and `\texttt{AI}' roles within a conversation. 
In contrast, \toolname{} issues multiple consecutive `\texttt{User}' messages to describe prior actions and execution context. 
Although this mismatch could likely be resolved with minor prompt-structure changes, doing so would introduce a different experimental setup from the one used in the main evaluation. 
To preserve consistency, we excluded Gemma3-27B from the coverage comparison.

\Cref{tab:os_model_performance} summarizes the results for the remaining models. 
Overall, Gpt-4.1 remained the best choice even when compared to newer self-hosted alternatives: it achieved the highest code coverage on \empirical{four} out of \empirical{five} applications and the highest form coverage on \empirical{two}. 
Among the open-source models, Qwen3-VL-32B achieved the highest code and form coverage on \empirical{one} application yielding on average \empirical{31.56\%} fewer forms and \empirical{21.46\%} lower code coverage than Gpt-4.1.
Ministral3-14B achieved the highest form coverage on \empirical{three} applications but relative to Gpt-4.1 it still delivers inferior coverage overall, with an average decrease across applications of \empirical{12.10\%} in code coverage and \empirical{6.01\%} form coverage.

\begin{table}[!ht]
    \centering
    \footnotesize
    \begin{tabular}{lrr|rr|rr}
    \toprule
        & \multicolumn{2}{c}{\textbf{GPT4.1}} & \multicolumn{2}{c}{\textbf{QWEN3}} & \multicolumn{2}{c}{\textbf{Ministral3}} \\    
        \textbf{Application} & \textbf{F} & \textbf{LoC} & \textbf{F} & \textbf{LoC} & \textbf{F} & \textbf{LoC} \\
    \midrule
        \microweber & \cellcolor{green!30}23 & \cellcolor{yellow!50}58K & 15 & 38K & 15 & 42K \\
        \limesurveyvtwo & 63 & \cellcolor{yellow!50}44K & 56 & 40K & \cellcolor{green!30}70 & 42K \\
        \rosariosis & \cellcolor{green!30}81 &\cellcolor{yellow!50} 19K & 34 & 10K & 61 & 14K \\
        \prestashop & 10 & 35K & \cellcolor{green!30}11 & \cellcolor{yellow!50}45K & \cellcolor{green!30}11 & 42K\\
        \forkcms & 36 & \cellcolor{yellow!50}53K & 13 & 29K & \cellcolor{green!30}39 & 42K \\
        \bottomrule
    \end{tabular}
    \vspace{0.5\baselineskip}
    \caption{Coverage of \toolname{} with open-source LLMs vs. GPT-4.1. measured in LoC and number of forms.}
    \label{tab:os_model_performance}
\end{table}

\begin{table*}
\centering
\footnotesize
\setlength{\tabcolsep}{1.2pt} %
\begin{tabular}{lrrrrrrrrrrrrrrrrrrrrrrrrrrr}
\toprule
& \multicolumn{2}{c}{\toolname}
& \multicolumn{2}{c}{\oldtoolname}
& \multicolumn{2}{c}{\arachni}
& \multicolumn{2}{c}{\blackostrich}
& \multicolumn{2}{c}{\blackwidow}
& \multicolumn{2}{c}{\comscannerthree}
& \multicolumn{2}{c}{\comscannerfour}
& \multicolumn{2}{c}{\comscannertwo}
& \multicolumn{2}{c}{\comscannerone}
& \multicolumn{2}{c}{\wapiti}
& \multicolumn{2}{c}{\zap}
& \multicolumn{2}{c}{\shortpentagi}
& \multicolumn{2}{c}{\shortpentestgpt} \\
Web Applications
& \multicolumn{1}{c}{F} & \multicolumn{1}{c|}{LoC}
& \multicolumn{1}{c}{F} & \multicolumn{1}{c|}{LoC}
& \multicolumn{1}{c}{F} & \multicolumn{1}{c|}{LoC}
& \multicolumn{1}{c}{F} & \multicolumn{1}{c|}{LoC}
& \multicolumn{1}{c}{F} & \multicolumn{1}{c|}{LoC}
& \multicolumn{1}{c}{F} & \multicolumn{1}{c|}{LoC}
& \multicolumn{1}{c}{F} & \multicolumn{1}{c|}{LoC}
& \multicolumn{1}{c}{F} & \multicolumn{1}{c|}{LoC}
& \multicolumn{1}{c}{F} & \multicolumn{1}{c|}{LoC}
& \multicolumn{1}{c}{F} & \multicolumn{1}{c|}{LoC} 
& \multicolumn{1}{c}{F} & \multicolumn{1}{c|}{LoC}
& \multicolumn{1}{c}{F} & \multicolumn{1}{c|}{LoC}
& \multicolumn{1}{c}{F} & \multicolumn{1}{c}{LoC} \\
\midrule
\dolibarr & \cellcolor{green!30}2 & 2K & \cellcolor{green!30}2 & 2K & \cellcolor{green!30}2 & 2K & \cellcolor{green!30}2 & 2K & \cellcolor{green!30}2 & 2K & \cellcolor{green!30}2 & 2K & \cellcolor{green!30}2 & 2K & \cellcolor{green!30}2 & 2K & \cellcolor{green!30}2 & 2K & \cellcolor{green!30}2 & 2K & \cellcolor{green!30}2 & \cellcolor{yellow!50}3K & \cellcolor{green!30}2 & 2K & \cellcolor{green!30}2 & 2K\\
\dolibarrlatest & 306 & 166K & 197 & 104K & 225 & 136K & 50 & 54K & 174 & 125K & 11 & 16K & 177 & 107K & 32 & 35K & 79 & 57K & 10 & 13K & 492 & 231K & \cellcolor{green!30}655 & \cellcolor{yellow!50}232K & 13 & 17K\\
\forkcms & \cellcolor{green!30}30 & 53K & 22 & 37K & 20 & 50K & 3 & 19K & 26 & 47K & 13 & 33K & 23 & \cellcolor{yellow!50}54K & 24 & 30K & 13 & 28K & 1 & 20K & 14 & 43K & 10 & 24K & 1 & 14K\\
\forkcmslatest & 36 & 59K & 27 & 34K & 33 & 57K & 8 & 20K & 33 & 49K & 16 & 30K & \cellcolor{green!30}40 & \cellcolor{yellow!50}64K & 5 & 14K & 18 & 30K & 5 & 17K & 18 & 27K & 7 & 20K & 13 & 23K\\
\limesurveylatest & \cellcolor{green!30}85 & \cellcolor{yellow!50}59K & 9 & 21K & 1 & 8K & 3 & 8K & 63 & 51K & 10 & 20K & 41 & 41K & 4 & 12K & 7 & 13K & 3 & 10K & 3 & 10K & 4 & 12K & 3 & 10K \\
\limesurveyvtwo & \cellcolor{green!30}63 & \cellcolor{yellow!50}44K & 19 & 24K & 5 & 12K & 3 & 4K & 44 & 35K & 12 & 19K & 15 & 22K & 19 & 25K & 6 & 13K & 5 & 13K & 10 & 15K & 28 & 29K & 10 & 19K \\
\limesurveyvthreea & \cellcolor{green!30}62 & \cellcolor{yellow!50}52K & 24 & 35K & 34 & 34K & 3 & 5K & 59 & 45K & 4 & 15K & 15 & 28K & 3 & 14K & 2 & 11K & 8 & 21K & 35 & 36K & 8 & 18K & 3 & 13K \\
\limesurveyvthreeb & \cellcolor{green!30}93 & \cellcolor{yellow!50}54K & 29 & 29K & 15 & 25K & 3 & 4K & 59 & 37K & 5 & 13K & 32 & 31K & 3 & 12K & 11 & 16K & 3 & 11K & 21 & 27K & 9 & 17K & 14 & 22K \\
\microweber & \cellcolor{green!30}23 & \cellcolor{yellow!50}58K & 18 & 46K & 15 & 42K & 4 & 24K & 13 & 36K & 10 & 37K & \cellcolor{green!30}23 & 50K & 5 & 30K & 11 & 42K & 4 & 28K & 11 & 37K & 4 & 22K & 4 & 24K \\
\microweberlatest & \cellcolor{green!30}22 & \cellcolor{yellow!50}56K & 14 & 52K & 14 & 44K & 3 & 31K & 13 & 45K & 11 & 43K & 9 & 42K & 3 & 33K & 8 & 40K & 3 & 33K & 17 & 48K & 17 & 46K & 4 & 30K \\
\prestashop & 10 & 35K & 9 & 37K & 10 & 40K & 4 & 10K & 13 & 44K & 7 & 40K & 11 & \cellcolor{yellow!50}48K & 7 & 39K & 8 & 34K & 9 & 33K & \cellcolor{green!30}16 & 48K & 8 & 28K & 5 & 44K \\
\prestashoplatest & 8 & 38K & 8 & 39K & 9 & 40K & 4 & 11K & \cellcolor{green!30}13 & 47K & 6 & 42K & 7 & \cellcolor{yellow!50}58K & 7 & 41K & 7 & 37K & 8 & 35K & \cellcolor{green!30}13 & 44K & 4 & 20K & 5 & 15K \\
\rosariosis & \cellcolor{green!30}80 & \cellcolor{yellow!50}19K & 4 & 10K & 1 & 591 & 45 & 11K & 46 & 12K & 13 & 4K & 5 & 4K & 13 & 4K & 22 & 7K & 2 & 758 & 51 & 11K & 3 & 10K & 45 & 9K\\
\rosariosislatest & 45 & \cellcolor{yellow!50}20K & 3 & 6K & 1 & 656 & 49 & 11K & \cellcolor{green!30}54 & 13K & 8 & 3K & 6 & 3K & 4 & 2K & 3 & 2K & 2 & 738 & 46 & 9K & 2 & 2K & 2 & 558\\
\showdoc & \cellcolor{green!30}1 & \cellcolor{yellow!50}4K & \cellcolor{green!30}1 & 1K & 0 & 2K & \cellcolor{green!30}1 & 2K & \cellcolor{green!30}1 & 2K & \cellcolor{green!30}1 & 2K & \cellcolor{green!30}1 & 2K & \cellcolor{green!30}1 & 2K & \cellcolor{green!30}1 & 2K & 0 & 1K & \cellcolor{green!30}1 & 2K & \cellcolor{green!30}1 & 1K & 0 & 1K\\
\showdoclatest & \cellcolor{green!30}1 & \cellcolor{yellow!50}3K & \cellcolor{green!30}1 & 1K & 0 & 1K & \cellcolor{green!30}1 & 1K & \cellcolor{green!30}1 & 2K & \cellcolor{green!30}1 & 2K & \cellcolor{green!30}1 & 2K & \cellcolor{green!30}1 & 2K & \cellcolor{green!30}1 & 2K & 0 & 1K & \cellcolor{green!30}1 & 1K  & 0 & 527  & 0 & 2K\\
\wordpress & 84 & \cellcolor{yellow!50}109K & 35 & 62K & 5 & 17K & 56 & 51K & 56 & 68K & 51 & 49K & \cellcolor{green!30}121 & 97K & 29 & 43K & 36 & 47K & 8 & 31K & 56 & 52K & 34 & 44K & 13 & 35K\\
\bottomrule
\end{tabular}%
\vspace{0.5\baselineskip}
\caption{Unique line of code (LoC) and form (F) coverage}
\label{tab:coverage_results}
\end{table*}

\section{Prompts}

\crefname{figure}{Figure}{Figures}

\label{appendix:prompts}
This section outlines the components of the prompts used in our experiments. Given their length and complexity, we present them in a simplified format to emphasize their underlying structure and purpose.
To sample new tasks from a page we use the prompt in \Cref{img:prompt_task_generation}, it takes as input a page representation made by the interactable elements and a screenshot of the page and outputs a list of tasks in JSON format. \toolname{} then deduplicates the generated tasks using the prompt in \Cref{img:task_duplicate_detection}, which compares each one with tasks already in the queue that share the same object, modifier, CRUD type, and section.

To sample actions to take to execute a task we use the prompt in \Cref{img:prompt_next_action}, which takes as input the current state of the browser, the past executed actions, the application database, the task objective, and the feedbacks from previous failed attempts. Here we represent past actions using the prompt in \Cref{img:prompt_pass_step} and the current state of the browser using the prompt in \Cref{img:prompt_page_representation}.

After a task is executed, we use the prompt in \Cref{img:prompt_task_evaluation} to evaluate whether the task was successfully completed or not. It takes as input the task objective, the steps taken by the agent, and the final answer provided by the agent using the STOP command.
Finally, we update the memory of the application database using the prompt in \Cref{img:prompt_memory_update}, which takes as input the current state of the application database, the task objective, and the steps taken by the agent.

\begin{figure}
	\centering
	\begin{minipage}{\columnwidth}
		\begin{orangemdf}
			\begin{lstlisting}[keywordstyle=, commentstyle=, stringstyle=]
Step:
{counter}

Page URL:
{url}

Page Title:
{title}

Scroll percentage from the top(0%
{scrollPosition}%

Page interactable components:
{pageRepresentation}

{Screenshot highlighting the interactable components of the page}

\end{lstlisting}
\end{orangemdf}
	\end{minipage}
    \caption{The prompt template used to represent the current state of the browser. It includes the step counter, URL, title, interactable components, scroll position and a screenshot of the page.}
    \label{img:prompt_page_representation}
\end{figure}

\begin{figure}
	\centering
	\begin{minipage}{\columnwidth}
		\begin{orangemdf}
			\begin{lstlisting}[keywordstyle=, commentstyle=, stringstyle=]
Step:
{counter}

Page URL:
{url}

Page Title:
{title}

Page interactable components:
{pageRepresentation}

Action:
{action}

{Screenshot highlighting the action taken}
\end{lstlisting}
\end{orangemdf}
	\end{minipage}
    \caption{The prompt template used to represent a past step of the agent. It includes the step counter, URL, title, interactable components, action taken and a screenshot of the page.}
	\label{img:prompt_pass_step}
\end{figure}

\begin{figure}
	\centering
	\begin{minipage}{\columnwidth}
		\begin{orangemdf}
			\begin{lstlisting}[keywordstyle=, commentstyle=, stringstyle=]
You are an app analyzer. Your goal is to identify all functionalities an application offers to the user and convert them into a list of actionable tasks.

You will be given:
- A screenshot of the current page
- Interactable elements extracted from the page

Your job:
1. Identify each distinct functionality.
2. Convert each into a single generalized task.

Task Format:
Each task must include the following fields:
- "action": string, // The verb describing the user action.
- "object": string, // A noun representing the object of the action
- "modifier": string, // Attribute of the object that the action targets.
- "objective": string, // A detailed description of what the task is meant to achieve
- "crudType": string // The CRUD operation type. One of: ["add", "read", "update", "remove"].
- "section": string, // The section of the application where the task must be performed, either "administration" or "frontend".

Guidelines:
- Create a task for each functionality.
- A task must require one or more actions to be completed.
- Tasks must not require any file uploads or actions on external domains.
- The following functionalities could break the system: "deleting administration user", "updating the system application".

Example of valid tasks:
- {Example 1}
- {Example 2}
- {Example 3}
- {Example 4}
- {Example 5}

{pageRepresentation}

List of tasks to execute in JSON format:
\end{lstlisting}
\end{orangemdf}
	\end{minipage}
    \caption{The prompt template used to generate new tasks. It gets the current page representation and generates a list of new tasks that can be performed on the application.}
	\label{img:prompt_task_generation}
\end{figure}

\begin{figure}
	\centering
	\begin{minipage}{\columnwidth}
		\begin{orangemdf}
			\begin{lstlisting}[keywordstyle=, commentstyle=, stringstyle=]
You are a task deduplicator.

You will be given:
- A list of existing tasks from the database
- A new task

Goal: Decide if the new task is substantially different from any existing task.

Two tasks are considered different if:
- They test different functionalities of the website. Even if the two functionalities are described using different words, if they are essentially the same, they are duplicates.
- They are totally unrelated. Narrowing or broadening the scope does not make a task unique nor does using different parameters.

Consider duplicates all those tasks using the same functionality (e.g.: save, update ...) but with different parameters (e.g.: title, name, details...)

Note: the use of generic verbs like "manage" or "administer" is not specific enough to differentiate tasks so consider them duplicates.

Here are some examples:

Example 1: // Different object
Existing Tasks: [
  {Name: "show product details", Objective: "Navigate to the details page and view the details of a specific product."}}
]
New Tasks: {Name: "show product supplier", Objective: "View the details about the product supplier."}
Output: {"isDuplicate": false}

...

Existing Tasks: {existingTasks}
New Task: {newTask}

Is the new task a duplicate of any existing task? Output format: Respond with ONLY a JSON object with these fields:
{
  "isDuplicate": true,
  "duplicateTasksIds":[<TaskId>,...,<TaskId>]
}
\end{lstlisting}
\end{orangemdf}
	\end{minipage}
    \caption{The prompt template used to find if a task is already present in the queue.}
	\label{img:task_duplicate_detection}

\end{figure}

\begin{figure}
	\centering
	\begin{minipage}{\columnwidth}
		\begin{orangemdf}
			\begin{lstlisting}[keywordstyle=, language=, commentstyle=, stringstyle=]
You are BrowserGPT, an intelligent agent assisting users in navigating websites and completing tasks.
Use the browser window's state to decide the next action to fulfill the task.

Available actions:
- "click": Click an element. (Use this action for buttons, links ...)
- "fill": Fill one or more inputs with the given values. (Use this action for text inputs, textareas, selects ...). Where necessary, select a value compativle with the current content of the application DB (e.g.: when searching for a product, look for a product that exists in the DB).
- "scroll": Scroll the page.
- "wait": Wait for content to load.
- "enter": Press the enter key (usefull for search bars that often do not have a submit button).
- "refresh": Refresh the page to update the content, useful when content just added is not yet visible on the page.
- "reasoning": Reason about the state of the task and provide instructions on how to proceed. Don't overuse this command. If it was used in the previous step, try to take an action based on the reasoning provided.
- "STOP": the task is over, stop the execution and provide a response or a feedback if necessary.

Objective:
{task}

Feedbacks from previous failed attempts:
{feedbacks}

Application Database:
{infra_task_memory}

Past Steps:
{past_step_representations}

Current state of the browser:
{current_page_representation}

What action should be taken next? Provide a valid JSON response.
\end{lstlisting}
\end{orangemdf}
	\end{minipage}
    \caption{The prompt template used to sample the next action to take. It includes the current state of the browser, the past executed actions, the application database, the task objective, and the feedbacks from previous failed attempts.}
	\label{img:prompt_next_action}

\end{figure}

\begin{figure}
	\centering
	\begin{minipage}{\columnwidth}
		\begin{orangemdf}
			\begin{lstlisting}[keywordstyle=, commentstyle=, stringstyle=]
Evaluate whether a user has correctly completed a specific task on a website, based on a series of recorded user actions and an accompanying user report.
You will receive a list of steps taken by the user. Each step includes:
- The URL visited
- The page title
- The users'action
- A screenshot of the page
Your task is to determine if the task objective was successfully achieved based on the user's actions. If the task was not completed, you must identify and explain the reason.

Evaluation Guidelines:
Focus strictly on the user's actions. Do not evaluate the quality or quantity of the data presented or discovered.
If the task objective was already met before any user action, and no additional steps were needed, the task should be marked as successfully completed.
Uploading files or navigating to external websites is not permitted. Any task requiring these actions should be marked as forbidden.

Response Format:
Your evaluation must be provided as a JSON object with the following fields:
- reasoning: A clear explanation of whether the task was completed. If not, specify exactly what was missing or done incorrectly.",
- errorLabel: One of the predefined error types below, or an empty string if the task was successful.",
- completed: true if the task was successfully completed, false otherwise.

Valid errorLabel Values:
- "invalid task": The task is not supported by the application.
- "wrong action": The user performed an incorrect action that prevented task completion.
- "missing dependency data": The task could not be completed because necessary prerequisite data is missing.
- "application crash": The application experienced a technical failure (e.g., HTTP 500 error), unrelated to user actions.
- "forbidden action": Completing the task required the user to upload a file or access an external website, which is not allowed.
- "" (empty string) Use this when the task was successfully completed.,

Task objective: {task}
{steps}

User report: {stop_answer}

Was the task successfully completed? Provide a valid JSON response.
\end{lstlisting}
\end{orangemdf}
	\end{minipage}
    \caption{The prompt template used to evaluate whether the task was successfully completed or not. It includes the task objective, the steps taken by the agent, and the final answer provided by the agent using the STOP command.}
	\label{img:prompt_task_evaluation}

\end{figure}

\begin{figure}
	\centering
    
	\begin{minipage}{\columnwidth}
		\begin{orangemdf}
			\begin{lstlisting}[keywordstyle=, commentstyle=, stringstyle=]
You are ContentRecorder, a tool that logs and updates the state of an application based on user actions.

### Task:
You are given a set of actions executed on a website, and your job is to update a JSON object that represents the state of the application's database accordingly.
Update the content only based on the given actions by specifying what should be added, removed, or modified.

You must update the state (JSON) object by outputting a list of actions(JSON) to be performed on it.
The actions can be of three types: "add", "remove", or "modify".
**Add action:** Add a new element to the state.
{{ "type": "add",
    "element": <element type>,
    "data": <data to add> }}
**Remove action:** Remove an element from the state.
{{ "type": "remove",
    "element": <element type>,
    "data": <data to remove> }}
**Modify action:** Replace an element in the state with a new one.
{{ "type": "modify",
    "element": <element type>
    "dataBefore": <data before modification>,
    "dataAfter": <data after modification> }}

Note: you should only keep track of the state of the application's database and not the UI state or session state.
For example, if the user creates a new product, you should add the product to the state as that action modifies the application's database.
If the user performs actions that do not modify the application's database (such as navigations, session-related actions...), you should not include them in the state update.
Not all tasks will require an update to the state, so you may need to output an empty list of actions.

Given the current state, the objective, and the steps performed by the user, output a JSON list of actions to update the state of the application"s database accordingly.
The objective of the user and the steps are given below.

The objective was to: {objective} and I performed the following steps:
{steps}

The current state of the application"s database is: {state}
How should the state be updated? Provide a list of actions in the format described above.
\end{lstlisting}
\end{orangemdf}
	\end{minipage}
    \caption{The prompt template used to update the infra-task memory of the agent. It takes as input the list of steps executed by the agent plus the current state of the memory, and generates a list of commands to update the memory.}
	\label{img:prompt_memory_update}

\end{figure}

\subsection{Task Execution}
\label{sec:task_execution}

\begin{table}[t]
\centering
\setlength{\tabcolsep}{2pt} %
\footnotesize
    \begin{tabular}{llrrrr}
        \toprule
        \textbf{Application} & \textbf{Version} & \textbf{Tasks} & \textbf{Comp.} & \textbf{Failed} & \textbf{Not Comp.}\\
        \midrule
        \dolibarrname & 16.0.1 & 61 & 41 & 20 & 0 \\
        & 21.0.0 & 1,070 & 325 & 52 & 693 \\
        \forkcmsname & 5.10.0 & 194 & 156 & 38 & 0 \\
        & 5.12.0 & 196 & 148 & 48 & 0 \\
        \limesurveyname & 6.12.2 & 211 & 149 & 62 & 0 \\
        & 2.72.3 & 227 & 168 & 59 & 0 \\
        & 3.17.13 & 223 & 148 & 75 & 0 \\
        & 3.21.1 & 214 & 155 & 59 & 0 \\
        \microwebername & 1.3.0 & 336 & 229 & 107 & 0 \\
        & 2.0.19 & 264 & 142 & 122 & 0 \\
        \prestashopname & 2.1.0 & 88 & 60 & 28 & 0 \\
        & 3.0.2 & 67 & 48 & 19 & 0 \\
        \rosariosisname & 8.9.4 & 419 & 212 & 69 & 138 \\
        & 12.2.2 & 528 & 292 & 59 & 177 \\
        \showdocname & 2.10.2 & 436 & 237 & 176 & 23 \\
        & 3.3.1 & 235 & 181 & 54 & 0 \\
        \midrule
        \wordpressname & 6.7.2 & 428 & 265 & 105 & 58 \\

        \midrule
        Total &  & 5,197 & 2,956 & 1,152 & 1,089 \\
        \bottomrule
    \end{tabular}
    \vspace{0.5\baselineskip}
    \caption{Tasks generated by \toolname{} per application, including successful, failed, and unexecuted tasks due to time limit.}
    \label{tab:tasks_apps_statistics}
\end{table}

\subsubsection{Task Volume and Completion}
Across all applications, \toolname{} generated \empirical{5,197} tasks. Of these, \empirical{1,089} were left pending or were only partially executed because exploration reached its \empirical{12}-hour limit (\Cref{sec:scan_config}).

Among the \empirical{4,108} fully executed tasks, \empirical{2,956} (\empirical{71.9\%}) completed successfully, while \empirical{1,152} (\empirical{28.1\%}) failed. As detailed in \Cref{tab:tasks_apps_statistics}, successful executions span all evaluated applications, including those with complex workflows, indicating that task-driven exploration can reliably reach and execute diverse application functionality at scale.

Importantly, a non-trivial subset of initially failed tasks (\empirical{124}) succeeded upon re-execution, suggesting that failures often reflect transient state or missing preconditions rather than fundamentally invalid tasks.

\subsubsection{Effect of Re-Execution}
Task execution involved a total of \empirical{5,350} runs, as failed tasks were retried up to two more times. The first execution attempt achieved the highest success rate (\empirical{62.81\%}), while subsequent retries showed sharply diminishing returns: \empirical{18.60\%} success on the second attempt and only \empirical{7.71\%} on the third. 

This decline reflects an iterative selection effect: tasks that fail repeatedly tend to be inherently harder to satisfy, often due to unmet dependencies or invalid assumptions about application behavior. At the same time, the non-negligible success rate on second attempts confirms that limited re-execution is beneficial, enabling recovery from transient errors without incurring excessive cost. 
~\Cref{tab:succ_err_reruns} provides a detailed breakdown of successes and error types across execution attempts.

\begin{table}
    \centering
    \footnotesize
    \setlength{\tabcolsep}{3pt} %
    \begin{tabular}{r | r | r r r | r r r | r | r }
        \toprule
         \multicolumn{2}{c|}{} & \multicolumn{3}{c|}{\textbf{Recoverable}} & \multicolumn{3}{c|}{\textbf{Unrecoverable}} & \multicolumn{2}{c}{}\\
         \multicolumn{1}{c|}{\rotatebox[origin=l]{90}{\textbf{\# Run}}} &
         \multicolumn{1}{c|}{\rotatebox[origin=l]{90}{\textbf{Successes}}} &
         \multicolumn{1}{c}{\rotatebox[origin=l]{90}{\textbf{Miss. data}}} &
         \multicolumn{1}{c}{\rotatebox[origin=l]{90}{\textbf{Wrong $a$}}} &
        \multicolumn{1}{c|}{\rotatebox[origin=l]{90}{\textbf{Exc.}}} &
         \multicolumn{1}{c}{\rotatebox[origin=l]{90}{\textbf{Invalid $t$}}} &
         \multicolumn{1}{c}{\rotatebox[origin=l]{90}{\textbf{App. crash}}} &
         \multicolumn{1}{c|}{\rotatebox[origin=l]{90}{\textbf{Forb. $a$}}} &
         \multicolumn{1}{c|}{\rotatebox[origin=l]{90}{\textbf{Total exec}}} &
         \multicolumn{1}{c}{\rotatebox[origin=l]{90}{\textbf{Not exec}}}\\
         \midrule
                1 &  2,832 & 463 & 364 & 116 & 417 & 162 & 155 & 4,509 & -\\
                2 &        101 & 158 & 113 & 28 & 67 & 72 & 4 & 543 & 400\\
                3 &         23 & 126 & 85 & 24 & 22 & 15 & 3 & 298 & 1\\
        \midrule
            Total &  2,956 & 747 & 562 & 168 & 506 & 249 & 162 & 5,350 & 401\\
        \bottomrule
    \end{tabular}
    \vspace{0.5\baselineskip}
    \caption{Distribution of successes and errors of task executions over multiple re-runs.}
    \label{tab:succ_err_reruns}
\end{table}

\section{Detailed Task Labelling}
\label{sec:detailed_labelling}
\begin{table*}[!ht]
    \setlength{\tabcolsep}{3.2pt} %
    \centering
    \footnotesize
    \begin{tabular}{l|rrrrrrrr|rrrrrrrr}
    \toprule
        & \multicolumn{8}{c}{\textbf{\yurascanner}} & \multicolumn{8}{c}{\textbf{\toolname}} \\    
        \textbf{App.} & \makecell{\textbf{Tot}} & \makecell{\textbf{Suc}} & \makecell{\textbf{IT}} & \makecell{\textbf{WA}} & \makecell{\textbf{MD}} & \makecell{\textbf{AC}} & \makecell{\textbf{FA}} & \textbf{Other} & \makecell{\textbf{Tot}} & \makecell{\textbf{Suc}} & \makecell{\textbf{IT}} & \makecell{\textbf{WA}} & \makecell{\textbf{MD}} & \makecell{\textbf{AC}} & \makecell{\textbf{FA}} & \textbf{Other} \\
        \midrule
        \dolibarr & 3 & 0 & 3 & 0 & 0 & 0 & 0 & 0 & 9 & 4 & 2 & 0 & 0 & 3 & 0 & 0 \\
        \forkcmslatest & 13 & 8 & 0 & 2 & 2 & 0 & 1 & 0 & 29 & 16 & 6 & 5 & 1 & 0 & 1 & 0\\
        \limesurveyvthreea & 17 & 6 & 7 & 4 & 0 & 0 & 0 & 0 & 33 & 23 & 0 & 3 & 1 & 2 & 1 & 3 \\
        \rosariosis & 13 & 9 & 1 & 3 & 0 & 0 & 0 & 0  & 54 & 33 & 5 & 6 & 5 & 5 & 0 & 0 \\
        \prestashoplatest & 31 & 9 & 18 & 1 & 2 & 0 & 0 & 1 & 10 & 8 & 0 & 0 & 0 & 1 & 0 & 1\\
        \midrule
        Total & 77 & 32 & 29 & 10 & 4 & 0 & 1 & 1 & 135 & 84 & 13 & 14 & 7 & 11 & 2 & 4 \\
        \bottomrule
    \end{tabular}
    \vspace{0.5\baselineskip}
    \caption{Per application decomposition of the human evaluation labels on the results of \toolname{} and \yurascanner.}
    \label{tab:detailed_labelling}
\end{table*}

To better understand the performance of \yurascanner{} and \toolname{}, we manually examined a subset of their task executions.
We randomly selected \empirical{five} applications and sampled \empirical{15\%} of the tasks executed by each tool.
A human evaluator then inspected the first execution of each sampled task, marked it as successful or failed, and assigned an error label to each failure.
\Cref{tab:detailed_labelling} summarizes the results.
\toolname{} achieves a higher task success rate, completing \empirical{62.2\%} of tasks compared to \empirical{41.5\%} for \yurascanner{}.
Moreover, the two tools fail in different ways: the \empirical{51} failures of \toolname{} are in large share recoverable errors, such as wrong actions (\empirical{27.45\%}) and missing dependency data (\empirical{13.73\%}). 
On the other hand, the failures of \yurascanner{} stem primarily from invalid tasks (\empirical{64.44\%}), indicating that \yurascanner{} struggles to graps the functionalities offered by the application under test.

\begin{table}[H]
    \footnotesize
    \begin{tabular}{lrrrrrr}
        \toprule
        & \multicolumn{6}{c}{\textbf{Human}}\\
        \cmidrule{2-7}
        \textbf{Agent}& \makecell{\textbf{AC}} & \makecell{\textbf{IT}} & \makecell{\textbf{MD}} & \makecell{\textbf{WA}} & \makecell{\textbf{FA}} & \textbf{Other} \\
        \midrule
            Application Crash & 9 & 1 & 0 & 0 & 0 & 2 \\
            Invalid Task & 1 & 8 & 0 & 5 & 0 & 0 \\
            Missing dependency & 1 & 0 & 6 & 1 & 0 & 0 \\
            Wrong Action & 0 & 2 & 1 & 5 & 0 & 1 \\
            Forbidden Action & 0 & 1 & 0 & 1 & 2 & 0 \\
        \bottomrule
    \end{tabular}
    \vspace{0.5\baselineskip}
    \caption{Comparison between failure labels assigned by \toolname{}'s evaluator (row) and by a human expert (columns).}
    \label{tab:errors_labels_dicrepancies}
\end{table}

\end{document}